\documentclass[letterpaper]{article} 
\usepackage{aaai2027}  
\usepackage[hyphens]{url}  
\usepackage{graphicx} 
\usepackage{natbib}  
\usepackage{caption} 
\usepackage{algorithm}
\usepackage{algorithmic}

\usepackage{newfloat}
\usepackage{listings}
\DeclareCaptionStyle{ruled}{labelfont=normalfont,labelsep=colon,strut=off} 
\floatstyle{ruled}
\newfloat{listing}{tb}{lst}{}
\floatname{listing}{Listing}

\usepackage{booktabs}

\usepackage{amsmath}
\usepackage{amsthm}
\usepackage{natbib}
\usepackage{cleveref}
\usepackage{mathtools}
\usepackage{amssymb}
\usepackage{tikz}
\usepackage{enumerate}

\usepackage{subcaption}
\usetikzlibrary{calc}

\newcommand{\mms}[2]{\text{MMS}_{#1}^{#2}}
\newcommand{\ordmms}[3]{\text{MMS}_{#1}^{#2,#3}}
\newcommand{\partitions}[2]{\Pi_{#2}(#1)}
\newcommand{\tw}{\textnormal{tw}}
\newcommand{\mmsrank}{\textup{\textsc{MMSRank}}}
\newcommand{\mmsrankadd}{\textup{\textsc{MMSRankAdd}}}
\newcommand{\fvsnum}{\textup{\textsc{FVSNum}}}
\newcommand{\maxcycle}{\textup{\textsc{MaxDisjointCycles}}}
\newcommand{\vertices}[1]{\textnormal{vert}(#1)}
\newcommand{\length}[1]{\text{length}(#1)}

\newtheorem{theorem}{Theorem}[section]
\newtheorem{corollary}[theorem]{Corollary}
\newtheorem{proposition}[theorem]{Proposition}
\newtheorem{lemma}[theorem]{Lemma}

\theoremstyle{definition}
\newtheorem{definition}[theorem]{Definition}

\allowdisplaybreaks

\nocopyright 

\title{Ordinal Maximin Guarantees in Graphical Cake Cutting}

\author {
    Xiaohui Bei\textsuperscript{\rm 1},
    Halvard Hummel\textsuperscript{\rm 2},
    Warut Suksompong\textsuperscript{\rm 3}
}
\affiliations {
    \textsuperscript{\rm 1}Nanyang Technological University, Singapore\\
    \textsuperscript{\rm 2}Norwegian University of Science and Technology, Norway\\
    \textsuperscript{\rm 3}National University of Singapore, Singapore
}

\begin{document}

\maketitle

\begin{abstract}
Graphical cake cutting models the allocation of a divisible resource forming the edges of a graph, where a typical objective is to ensure each agent a connected piece of sufficiently high value.
We study fairness guarantees for graphical cake cutting via the ordinal maximin share (MMS).
Even for additive valuations, we show that an allocation giving the full MMS to all agents may not exist.
For arbitrary monotone valuations, we establish bounds on the achievable ordinal MMS guarantees in terms of several graph parameters, including the number of edges, the maximum number of disjoint cycles, and the treewidth.
Our bounds significantly improve upon previously known bounds for various graph classes.
\end{abstract}

\section{Introduction}
\label{sec:intro}

Cake cutting is a classic problem concerning the fair allocation of a heterogeneous divisible resource---such as land, space, or time---among multiple agents.
Despite its playful framing, the problem has inspired substantial research in mathematics, economics, and more recently in computer science
\citep{BramsTa96,RobertsonWe98,Procaccia13,Procaccia16,LindnerRo24}.

In a typical cake-cutting model, the cake is represented by an interval.
While this one-dimensional representation is appropriate for allocating time within a day or space along a street, it becomes insufficient for more complex resources such as a road network.
In light of this, \citet{BeiSu21} introduced the model of \emph{graphical cake cutting}, where the cake is represented by the edges of an undirected graph.
This model has subsequently been explored by several researchers \citep{ElkindSeSu21,IgarashiZw24,YuenSu24,HankePi25,DeligkasEiGa26}.\footnote{See \Cref{sec:related-work} for further discussion of related work.}

Specifically, Elkind et al.~(2021) studied graphical cake cutting with respect to \emph{maximin share fairness}, a well-known fairness notion proposed by \citet{Budish11}.
An agent's \emph{maximin share (MMS)} is the largest value that she can guarantee for herself by specifying $n$ non-overlapping connected pieces of the cake and taking the lowest-value piece, where $n$ denotes the number of agents.
An allocation satisfies maximin share fairness---and is said to be an \emph{MMS allocation}---if it gives every agent at least her maximin share.
Assuming that individual points cannot be shared between agents, Elkind et al.~(2021) proved that if the graph is a forest, an MMS allocation always exists.
Moreover, their guarantee degrades gracefully for graphs with cycles: it is possible to attain a $1$-out-of-$(n+\fvsnum(G))$ MMS allocation, where $\fvsnum(G)$ denotes the \emph{feedback vertex set number} of a graph~$G$, that is, the smallest number of vertices whose removal makes~$G$ acyclic.
Here, for each $k$, an agent's \emph{$1$-out-of-$k$ MMS} is defined in a similar way as her MMS, except that she can specify $k$~pieces instead of~$n$.

The results of Elkind et al.~(2021) demonstrate the usefulness of maximin share fairness in graphical cake cutting.
In particular, their guarantees hold even for arbitrary monotone valuations, which are more general than additive valuations often assumed in the cake-cutting literature.\footnote{To see the challenges of handling nonadditive valuations, consider an instance where each agent has value~$0$ unless she receives almost the entire cake.
Clearly, it is impossible to provide a positive value to more than one agent. 
This renders the standard notion of \emph{proportionality}, or its multiplicative approximations, impotent.}
Nevertheless, their work leaves the important question of whether the bound of $n+\fvsnum(G)$ can be improved for each number of agents~$n$ and each graph~$G$.
In this work, we will show that for several cases, improvements are indeed possible.
Our investigation draws upon several graph-theoretic concepts, including treewidth, cactus graphs, and the maximum number of vertex-disjoint cycles.

\subsection{Our Results}
\label{sec:our-results}

As is standard in the cake-cutting literature, we assume that the agents have nonnegative, monotone, and continuous valuation functions.
We also assume that individual points cannot be shared between agents.
For each graph~$G$, we let $\mmsrank(G, n)$ denote the smallest integer~$k$ such that a $1$-out-of-$k$ MMS allocation always exists for $G$ and any valuation functions of the $n$~agents.
Our model and notation are described in \Cref{sec:prelim}.

First, in \Cref{sec:additive}, we focus on the case of additive valuations.
Elkind et al.~(2021) posed the question of whether a full (i.e., $1$-out-of-$n$) MMS allocation always exists for every graph~$G$ and every number of agents~$n$.\footnote{\label{fn:elkind-open}This is stated as Open Problem 3.5(b) in the extended version of their paper.}
We resolve this question in the negative: by leveraging results from the indivisible-goods setting, we show that for each $n\ge 3$, there exists a graph~$G$ and valuation functions of the $n$~agents that do not admit any MMS allocation.
This implies that a relaxation is necessary even under the additivity assumption.

Next, in \Cref{sec:arbitrary}, we consider arbitrary monotone valuations which are not necessarily additive.
We begin in \Cref{sec:properties} by establishing properties of $\mmsrank$.
Specifically, we prove an equivalence that allows $\mmsrank$ to be determined by analyzing overlaps among collections of partitions rather than reasoning directly about valuation functions, and further derive monotonicity properties of $\mmsrank$.
In \Cref{sec:lower-bound}, we provide a lower bound on $\mmsrank$ using the maximum number of vertex-disjoint cycles.
This complements the upper bound of Elkind et~al.~(2021) in terms of $\fvsnum$, and shows that this bound is tight for any graph in which no two cycles share an edge, including the class of cactus graphs.\footnote{The tightness holds for some number of agents $n$ depending on the graph.}

In \Cref{sec:upper-two}, we derive an upper bound on $\mmsrank$ for the case of two agents.
This bound, which is roughly the square root of the number of edges in the graph, significantly improves upon that of Elkind et al.~(2021) in terms of $\fvsnum$ for several graphs.
We then turn our attention to the case of complete graphs in \Cref{sec:complete-graphs}.
For two agents and the complete graph with $m$ vertices, we prove that the $\mmsrank$ is $\lfloor 2m/3\rfloor + 1$.
Despite there being only two agents, the large number of edges in a complete graph makes establishing this exact bound highly nontrivial.
Moreover, we establish a lower bound on $\mmsrank$ for any complete graph, which is tight up to an additive logarithmic factor.

Finally, in \Cref{sec:treewidth}, we examine $\mmsrank$ in relation to treewidth, another important graph parameter.
We demonstrate that $\mmsrank(G,n)$ is upper-bounded by $n + (n-1)\tw(G)$, where $\tw(G)$ denotes the treewidth of~$G$.
The proof of this result exploits properties of treewidth to ensure the existence of a ``satisfactory'' piece that can be given to some agent without interfering with too many satisfactory pieces of other agents.
We also show that this bound is already the best possible in terms of $\tw(G)$ and~$n$: for any $s\ge 2$ and any~$n$, there exists a graph~$G$ with treewidth~$s$ such that the bound is tight.
For certain graphs~$G$, this represents a much stronger guarantee than the $n + \fvsnum(G)$ bound of Elkind et~al.~(2021).

\subsection{Further Related Work}
\label{sec:related-work}

As mentioned earlier, cake cutting has been extensively explored over the past several decades---see the book chapters by \citet{Procaccia16} and \citet{LindnerRo24} for modern overviews.
A number of authors have imposed the constraint that each agent must receive a connected piece \citep{BeiChHu12,CechlarovaDoPi13,AumannDo15,ArunachaleswaranBaRa19,GoldbergHoSu20,BhaskarSrVa25,JankoJoSe26}.
Indeed, without the connectivity requirement, as \citet{Stromquist80} famously put it, an agent who only hopes for a modest interval of cake may be presented instead with a union of crumbs. 
Connectivity constraints are also frequently studied in the allocation of indivisible items \citep{BouveretCeEl17,Suksompong19,BiloCaFl22,BeiLaLu26}.

Upon introducing the graphical cake-cutting model, \citet{BeiSu21} studied it with respect to approximate proportionality.
In particular, they showed that there always exists a connected allocation that gives every agent at least $1/(2n-1)$ times her value for the entire cake.
However, their result relies crucially on the assumption that each vertex of the graph can be shared among multiple agents; these authors observed that without this assumption, no nontrivial approximation of proportionality can be guaranteed.
Elkind et al.~(2021) demonstrated that ordinal MMS can provide meaningful guarantees even when vertices cannot be shared, establishing the aforementioned bound of $n + \fvsnum(G)$ but leaving its tightness open.
\citet{IgarashiZw24} and \citet{YuenSu24} focused on another fairness notion called envy-freeness, while \citet{DeligkasEiGa26} investigated the computational complexity of this model.
\citet{HankePi25} examined consensus division of a graphical cake when agents may have unequal entitlements and each agent may receive more than one connected piece.

The concept of MMS was proposed by \citet{Budish11} and subsequently studied by numerous researchers.
Most of these studies focus on indivisible items and assume that valuations are additive.
However, nonadditive valuations have also gained increasing interest recently \citep{BarmanKr20,GhodsiHaSe22,SeddighinSe24,ChristodoulouChMa25,Feige25}.
Since MMS allocations are not guaranteed to exist in several settings, relaxations become necessary.
The most common way to relax MMS is to consider \emph{cardinal} (i.e., multiplicative) approximations.
However, for graphical cake cutting with nonadditive valuations, it is impossible to obtain meaningful cardinal approximations, even when there are only two agents.\footnote{For example, suppose the graph is a cycle.
The first (resp., second) agent has value close to~$0$ unless she receives the entire top (resp., left) half or the entire bottom (resp., right) half, in which case her value becomes~$1$.
Even though each agent's MMS is~$1$, any allocation necessarily leaves an agent with value close to~$0$.}
By contrast, Elkind et al.~(2021) illustrated that this is possible with \emph{ordinal} approximations.
Ordinal MMS has also been studied for indivisible goods \citep{AkramiGaSh24,ManurangsiSu25}, indivisible chores \citep{HosseiniSeSe22-chores,GargHuSe25}, and cake cutting with separation \citep{ElkindSeSu22,ElkindSeSu23}. 

We remark that an important distinction between graphical cake cutting and the allocation of indivisible goods on a graph lies in the fact that each indivisible good can have positive value and must be allocated as a whole to one agent, whereas in graphical cake cutting, each point or vertex has zero value, and each edge can be cut and allocated among agents arbitrarily.
This leads to significant differences in the results for the two settings.
For example, with additive valuations and a cycle graph, an MMS allocation always exists in graphical cake cutting\footnote{See the end of Section~3 of Elkind et al.~(2021).} but not in the indivisible-goods setting.
Nevertheless, our Proposition~\ref{prop:additive-reduction} establishes a formal connection between the two settings (across different graphs).

\section{Preliminaries}
\label{sec:prelim}

There is a set of agents $N = [n]$, where $[z]$ denotes $ \{1,2,\dots,z\}$ for any positive integer~$z$, and a cake represented by a simple\footnote{This assumption is without loss of generality, since self-loops and multiple edges can be represented in this model by inserting new vertices within these edges.} undirected graph $G = (V,E)$, which is nonempty but may be connected or not.
We assume that the graph contains at least one edge, so $|V| \ge 2$.
A \emph{piece (of cake)} is a finite union of intervals from one or more edges in~$E$; an endpoint of any such interval is said to be an \emph{endpoint} of the piece (no matter whether the interval contains this point or not).
The piece is said to be \emph{connected} if for any points $x$ and $y$ belonging to the piece, it is possible to get from~$x$ to~$y$ in $G$ without leaving the piece.
We assume that each agent must receive a connected piece---for simplicity, we use ``piece'' to refer to a connected piece from now on.
The set of vertices contained in a piece~$X$ is denoted by $\vertices{X}$.
A piece~$X$ is called an \emph{edge piece} if $|\vertices{X}| = 0$ (i.e., $X$ contains a single, possibly empty interval and no vertex), and a \emph{singleton piece} if $|\vertices{X}| = 1$.

Each agent $i\in N$ is endowed with a nonnegative, monotone, and continuous \emph{valuation function} $v_i$, which maps each (connected) piece to a nonnegative real number.
Note that continuity implies that a single point or vertex has value~$0$.
We further assume that valuation functions are additive in \Cref{sec:additive}, but do not make this assumption in \Cref{sec:arbitrary}.
For a positive integer~$k$, a \emph{$k$-partition} $\mathcal{P} = \{P_1,\dots,P_k\}$ is a collection of $k$~pieces of~$G$ such that $P_i\cap P_j = \emptyset$ for all distinct $i,j\in N$; we will often write \emph{partition} instead of \emph{$k$-partition} when $k$ is clear from the context.\footnote{We do not require a partition to cover the entire cake~$G$.
For example, if the number of connected components of~$G$ is greater than~$k$, there does not exist a $k$-partition that covers the entire cake.}
In particular, pieces are not allowed to overlap even in single points or vertices.
Denote by $\partitions{G}{k}$ the set of $k$-partitions of~$G$.
We now define the main fairness notion of our paper.
\begin{definition}
For an agent $i\in N$ and a positive integer~$k$, the \emph{$1$-out-of-$k$ maximin share ($1$-out-of-$k$ MMS)} of agent~$i$ is defined as
\[
\ordmms{G}{i}{k} \coloneqq \sup_{\mathcal{P} \in \partitions{G}{k}}\min_{P_\ell \in \mathcal{P}} v_i(P_\ell).
\]
As with the interval cake (Elkind et al.~2021), the supremum can be replaced by a maximum.
If $k = n$, we simply write $\mms{G}{i}$ and refer to this quantity as agent~$i$'s \emph{MMS}.
A partition $\mathcal{P}$ is called a \emph{$1$-out-of-$k$ MMS partition} (resp., \emph{MMS partition}) of agent~$i$ if every part of it yields value at least agent~$i$'s $1$-out-of-$k$ MMS (resp., MMS).
\end{definition}
An \emph{allocation} $\mathcal{A} = (A_1,\dots,A_n)$ is a list of $n$ disjoint pieces of $G$, where the piece~$A_i$ is allocated to agent~$i$ for each $i\in N$.
We say that $\mathcal{A}$ is a \emph{$1$-out-of-$k$ MMS allocation} if $v_i(A_i) \ge \ordmms{G}{i}{k}$ for all $i \in N$, and that it is an \emph{MMS allocation} if $v_i(A_i) \ge \mms{G}{i}$ for all $i \in N$.

For a graph $G$, we denote by $\mmsrank(G, n)$ the smallest integer $k$ such that a $1$-out-of-$k$ MMS allocation exists for the cake $G$ and $n$ agents, regardless of the agents' valuation functions. 
Further, following Elkind et al.~(2021), we define $\mmsrank(G)$ as
\[ \mmsrank(G) \coloneqq \max\{0, \max_{n \in \mathbb{N}} (\mmsrank(G, n) - n)\}.\]
In other words, $\mmsrank(G)$ is the smallest nonnegative integer~$k$ such that a $1$-out-of-$(n + k)$ MMS allocation always exists for $G$, regardless of the number of agents $n$ and their valuation functions.
Elkind et al.~(2021) proved an upper bound on $\mmsrank(G)$ in terms of the feedback vertex set number.
Specifically, the \emph{feedback vertex set number} of~$G$, denoted by $\fvsnum(G)$, is the smallest number of vertices whose removal makes~$G$ acyclic.
For example, $\fvsnum(G)$ is $0$ if $G$ is a tree and $1$ if $G$ is a cycle.
\begin{proposition}[Elkind et al.~2021]
\label{prop:FVSnum}
For any graph~$G$, it holds that $\mmsrank(G) \le \fvsnum(G)$.
\end{proposition}

\section{Additive Valuations}
\label{sec:additive}

In this section, we assume that the agents' valuations are \emph{additive}: if a piece~$P$ can be decomposed into disjoint pieces $P_1,\dots,P_k$, then an agent's value for $P$ is equal to the sum of her values for $P_1,\dots,P_k$.
Note that additivity is a common assumption in the cake-cutting literature \citep{Procaccia16}.

One can define $\mmsrankadd$ in a similar manner as $\mmsrank$ but restrict it to additive valuations.
Clearly, $\mmsrankadd(G)$ is at most $\mmsrank(G)$ for every graph~$G$.
Elkind et al.~(2021) observed that when $G$ is a cycle, $\mmsrankadd(G) = 0 < 1 = \mmsrank(G)$.
They also left open the question of whether there exists a graph~$G$ such that $\mmsrankadd(G) > 0$ (see our \Cref{fn:elkind-open}).
We will answer this question in the affirmative, by leveraging known results on MMS for indivisible goods.

In the \emph{indivisible-goods setting} \citep{BouveretCeEl17,IgarashiPe19,BeiIgLu22,BiloCaFl22}, we are given an undirected graph $G$.
Each vertex represents a good which can only be allocated as a whole, while the edges have no value and should not be allocated.
A set of goods is considered to be \emph{connected} if the corresponding vertices induce a connected subgraph of~$G$.
Every agent is required to receive a connected set of goods.
The ($1$-out-of-$k$) MMS in this setting is defined analogously as in graphical cake cutting, with only connected sets of goods considered.
The following proposition shows how a non-existence result for indivisible goods can be translated into a lower bound for graphical cake cutting.

\begin{proposition}
\label{prop:additive-reduction}
Let $G$ be a graph and $n,k$ be positive integers.
Suppose that in the indivisible-goods setting, there exist additive valuation functions $v_1,\dots,v_n$ of $n$~agents on vertices of~$G$ such that no $1$-out-of-$k$ MMS allocation to the $n$~agents exists.
Then, in graphical cake cutting, there exists a graph~$G'$ such that $\mmsrankadd(G',n) \ge k+1$.
\end{proposition}

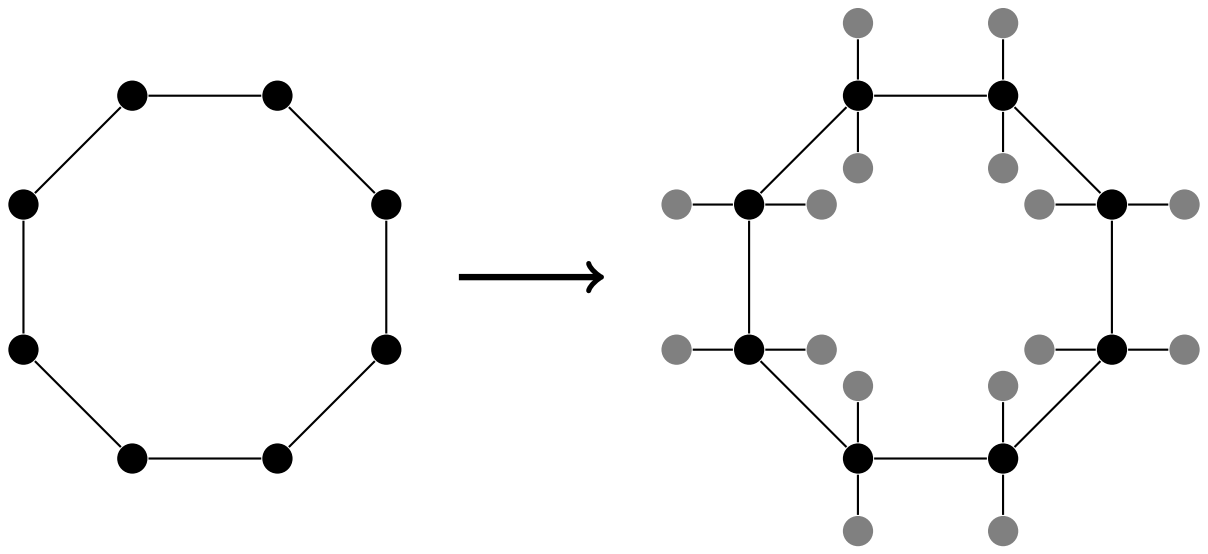
\begin{figure}
    \centering
    \begin{tikzpicture}[scale=0.96]
        \draw[every node/.append style={fill=black, circle, inner sep=0, minimum width=2mm}]
            (0, 0.75) node (u1) {}
            (0, 1.75) node (u2) {}
            (0.75, 2.5) node (u3) {}
            (1.75, 2.5) node (u4) {}
            (2.5, 1.75) node (u5) {}
            (2.5, 0.75) node (u6) {}
            (1.75, 0) node (u7) {}
            (0.75, 0) node (u8) {}
            ;

        \draw
            (u1) edge (u2)
            (u2) edge (u3)
            (u3) edge (u4)
            (u4) edge (u5)
            (u5) edge (u6)
            (u6) edge (u7)
            (u7) edge (u8)
            (u8) edge (u1)
            ;
            
        \draw[every node/.append style={fill=black, circle, inner sep=0, minimum width=2mm}]
            (5, 0.75) node (u1) {}
            (5, 1.75) node (u2) {}
            (5.75, 2.5) node (u3) {}
            (6.75, 2.5) node (u4) {}
            (7.5, 1.75) node (u5) {}
            (7.5, 0.75) node (u6) {}
            (6.75, 0) node (u7) {}
            (5.75, 0) node (u8) {}
            ;
            
        \draw[every node/.append style={fill=black!50, circle, inner sep=0, minimum width=2mm}]
            (4.5, 0.75) node (u1a) {}
            (5.5, 0.75) node (u1b) {}
            (4.5, 1.75) node (u2a) {}
            (5.5, 1.75) node (u2b) {}
            (5.75, 2) node (u3a) {}
            (5.75, 3) node (u3b) {}
            (6.75, 2) node (u4a) {}
            (6.75, 3) node (u4b) {}
            (7, 1.75) node (u5a) {}
            (8, 1.75) node (u5b) {}
            (7, 0.75) node (u6a) {}
            (8, 0.75) node (u6b) {}
            (6.75, -0.5) node (u7a) {}
            (6.75, 0.5) node (u7b) {}
            (5.75, -0.5) node (u8a) {}
            (5.75, 0.5) node (u8b) {}
            ;

        \draw
            (u1) edge (u2)
            (u1) edge (u1a)
            (u1) edge (u1b)
            (u2) edge (u3)
            (u2) edge (u2a)
            (u2) edge (u2b)
            (u3) edge (u4)
            (u3) edge (u3a)
            (u3) edge (u3b)
            (u4) edge (u5)
            (u4) edge (u4a)
            (u4) edge (u4b)
            (u5) edge (u6)
            (u5) edge (u5a)
            (u5) edge (u5b)
            (u6) edge (u7)
            (u6) edge (u6a)
            (u6) edge (u6b)
            (u7) edge (u8)
            (u7) edge (u7a)
            (u7) edge (u7b)
            (u8) edge (u1)
            (u8) edge (u8a)
            (u8) edge (u8b)
            ;

        \draw[very thick, ->] (3, 1.25) to (4, 1.25);
    \end{tikzpicture}
    \caption{Example of the construction of the graph~$G'$ from a graph~$G$ in the proof of Proposition~\ref{prop:additive-reduction}.}
    \label{fig:indivisible-reduction}
\end{figure}

\begin{proof}
Assume that $v_1,\dots,v_n$ exist as described in the proposition statement.
We construct the graph~$G'$ from~$G$ as follows.
For each vertex $x$ of~$G$, we create two new vertices $x',x''$, and add an edge from~$x$ to each of $x'$ and $x''$.
\Cref{fig:indivisible-reduction} illustrates this construction when $G$ is a cycle of length~$8$.
For each valuation function~$v_i$, let $\beta_i$ be the $1$-out-of-$k$ MMS of~$G$ in the indivisible-goods setting according to $v_i$.
To define the additive valuation functions $v'_1, \dots,v'_n$ in graphical cake cutting, we consider each edge $\{x,y\}$ of~$G'$.
Suppose without loss of generality that $x$ belongs to~$G$.
If $y$ also belongs to~$G$, the edge $\{x,y\}$ is worth~$0$ to all agents; otherwise, it is worth $\frac{1}{2}\cdot \min\{v_i(x),\beta_i\}$ to each agent $i\in N$.
The value of each edge is spread uniformly within the edge.

We claim that for each $i\in N$, the $1$-out-of-$k$ MMS of~$G'$ according to~$v'_i$ is at least $\beta_i$.
To see this, consider a $1$-out-of-$k$ MMS partition~$\mathcal{P}$ of the vertices of~$G$ according to~$v_i$; by definition, every part of~$\mathcal{P}$ has value at least $\beta_i$ according to~$v_i$.
Let $\mathcal{P}'$ be a partition of the graphical cake~$G'$ such that for each $\ell\in[k]$, the piece $P'_\ell$ contains all newly constructed edges incident to a vertex belonging to~$P_\ell$ together with all edges that connect two vertices belonging to~$P_\ell$.
Since $P_\ell$ is connected, so is $P'_\ell$.
We have
\begin{align*}
v'_i(P'_\ell) 
&= \sum_{x\in P_\ell} 2\cdot \frac{\min\{v_i(x),\beta_i\}}{2} 
= \sum_{x\in P_\ell} \min\{v_i(x),\beta_i\}.
\end{align*}
If $v_i(x) \ge \beta_i$ for some $x\in P_\ell$, this sum is at least $\beta_i$.
Else, $v_i(x) < \beta_i$ for all $x\in P_\ell$, and the sum becomes $\sum_{x\in P_\ell} v_i(x)  = v_i(P_\ell) \ge \beta_i$.
In either case, $v'_i(P'_\ell) \ge \beta_i$.
Since this holds for all $\ell\in [k]$, the $1$-out-of-$k$ MMS of~$G'$ according to~$v'_i$ is at least $\beta_i$, as claimed.

We now prove that $\mmsrankadd(G',n) \ge k+1$.
Assume for contradiction that $\mmsrankadd(G',n) \le k$.
Then, there exists a $1$-out-of-$k$ MMS allocation~$\mathcal{A}'$ of the graphical cake~$G'$ to $n$~agents with valuation functions $v'_1,\dots,v'_n$.
By the previous paragraph, each agent~$i$ receives value at least $\beta_i$ from~$\mathcal{A}'$.
Let $N^+$ be the set of all agents~$i$ such that $\beta_i > 0$.
Observe that in $\mathcal{A}'$, there cannot exist two agents from~$N^+$ who both receive at least one interval from either of the newly constructed edges incident to the same vertex~$x$ of~$G$.
Indeed, if there exist two such agents, then one of them receives \emph{only} intervals from these two edges, but not both edges fully---such an agent~$i$ would receive value strictly less than $\beta_i$, a contradiction.
Hence, for each vertex $x$ of~$G$, at most one agent from~$N^+$ receives intervals from the two newly constructed edges incident to~$x$.
Moreover, each agent in~$N^+$ must receive at least one interval from a newly constructed edge, since any edge incident to two vertices of~$G$ has value~$0$.

Consider the allocation~$\mathcal{A}$ of the vertices of~$G$ such that a vertex~$x$ is allocated to an agent~$i$ if and only if $i$ belongs to~$N^+$ and either receives at least one interval from a newly constructed edge incident to~$x$ or receives $x$ itself.
Agents outside~$N^+$ do not receive any vertex in~$\mathcal{A}$.
Since $\mathcal{A}'$ is connected, so is $\mathcal{A}$.
Moreover, when an agent~$i$ receives a vertex~$x$ in~$\mathcal{A}$, she derives value $v_i(x)$; this is at least $\min\{v_i(x),\beta_i\}$, the value that she derives from the edges incident to~$x$ in~$\mathcal{A}'$.
Therefore, agent~$i$'s value in~$\mathcal{A}$ is at least that in~$\mathcal{A}'$, which is at least $\beta_i$.
Agents outside~$N^+$ also trivially receive value $\beta_i = 0$.
This means that $\mathcal{A}$ is a $1$-out-of-$k$ MMS allocation, contradicting the property of $v_1,\dots,v_n$ assumed in the proposition statement.
It follows that $\mmsrankadd(G',n) \ge k+1$, as desired.
\end{proof}

By combining Proposition~\ref{prop:additive-reduction} with results on indivisible goods, we answer the question posed by Elkind et al.~(2021).

\begin{theorem}
\label{thm:additive-nonexistence}
For each $n\ge 3$, there exists a graph~$G$ such that $\mmsrankadd(G,n) > n$.
Therefore, there exists a graph~$G$ such that $\mmsrankadd(G) > 0$.
\end{theorem}

\begin{proof}
In the indivisible-goods setting, it is known that for each $n\ge 3$, there exist a cycle graph~$G$ and additive valuation functions $v_1,\dots,v_n$ of $n$~agents on the vertices of~$G$ such that no ($1$-out-of-$n$) MMS allocation to the $n$~agents exists \citep[p.~627]{LoncTr20}.
By Proposition~\ref{prop:additive-reduction}, in graphical cake cutting, for these values of~$n$, there exists a graph~$G'$ such that $\mmsrankadd(G',n) \ge n+1$.
Hence, there exists $G'$ such that $\mmsrankadd(G') \ge 1$.
\end{proof}

Note that the graphs~$G$ used in the proof of \Cref{thm:additive-nonexistence} are connected.
We next observe that the theorem ceases to hold when $n = 2$, even when graphs may not be connected.

\begin{proposition}  
\label{prop:additive-two}
$\mmsrankadd(G,2) = 2$ for any~$G$.
\end{proposition}

The proof of Proposition~\ref{prop:additive-two}, as well as all other omitted proofs, can be found in Appendix~\ref{app:omitted}.

\section{Arbitrary Valuations}
\label{sec:arbitrary}

In this section, we allow valuations to be arbitrary and, in particular, not necessarily additive.

\subsection{Basic Properties}
\label{sec:properties}

We start by investigating properties of $\mmsrank$.
First, we reinterpret $\mmsrank(G,n)$ in terms of collections of partitions.
For pieces $X$ and $Y$, we say that $X$ has a \emph{full-length overlap} with~$Y$ if $\length{X\cap Y} = \length{Y}$, where $\length{P}$ denotes the sum of lengths of the intervals contained in a piece~$P$.

\begin{proposition}
\label{prop:MMS-overlap}
Let $G$ be a graph and $n,k$ be positive integers.
The following three statements are equivalent.
\begin{enumerate}[(i)]
\item $\mmsrank(G,n) > k$.
\item There exists a collection $(\mathcal{P}_1,\dots,\mathcal{P}_n)$ of $k$-partitions of~$G$ for which there is no collection of $n$ pairwise disjoint pieces $(X_1,\dots,X_n)$ such that for each $i\in N$, the piece $X_i$ has a full-length overlap with a part of~$\mathcal{P}_i$.
\item There exists a collection $(\mathcal{P}_1,\dots,\mathcal{P}_n)$ of $k$-partitions of~$G$ for which there is no collection of $n$ pairwise disjoint pieces $(X_1,\dots,X_n)$ such that for each $i\in N$, it holds that $X_i \in \mathcal{P}_i$.
\end{enumerate}
\end{proposition}

Proposition~\ref{prop:MMS-overlap} implies that in order to determine $\mmsrank$, it is sufficient to consider overlaps in collections of partitions instead of reasoning about valuations.
While the key equivalence is between conditions (i) and (iii), condition~(ii) is useful as an intermediate condition in the proof and also interesting in its own right.

Next, we examine how $\mmsrank$ changes with modifications to the graph and the number of agents.
Recall that a graph~$G$ is called a \emph{minor} of a graph~$G'$ whenever $G$ can be obtained from~$G'$ by deleting vertices, deleting edges, contracting edges, or by any combination of these operations.
In an edge contraction, the edge is removed and the two vertices incident to the edge are merged.

\begin{proposition}
\label{prop:monotonicity}
Let $G,G'$ be graphs and $n,n'$ be positive integers such that $G$ is a minor of~$G'$ and $n\le n'$.
Then, $\mmsrank(G,n) \le \mmsrank(G',n')$.
\end{proposition}

\subsection{Lower Bound: Number of Disjoint Cycles}
\label{sec:lower-bound}

Elkind et al.~(2021) established that $\mmsrank(G)$ is upper-bounded by $\fvsnum(G)$, but did not discuss the tightness of this bound.
We shall complement their result by deriving a lower bound in the following theorem.\footnote{In fact, a similar idea is used in the proof of Theorem~4.6(b) of Elkind et al.~(2021). However, their result holds under separation constraints and only for a specific graph class.}
For any graph~$G$, denote by $\maxcycle(G)$ the maximum number of vertex-disjoint cycles in~$G$.

\begin{theorem}
\label{thm:lower-maxcycle}
For any graph~$G$, the following inequality holds: $\mmsrank(G) \ge \maxcycle(G)$.
\end{theorem}

\begin{proof}
Let $G$ be any graph, and let $C_1,\dots,C_r$ be vertex-disjoint cycles in~$G$ where $r = \maxcycle(G)$.
Let $k = 2r$ and $n = r+1$.
Consider a collection $(\mathcal{P}_1,\dots,\mathcal{P}_n)$ of $k$-partitions such that for each $i\in [n]$, the partition $\mathcal{P}_i$ contains two pieces in each of the cycles $C_1,\dots,C_r$.
Moreover, for all distinct $i,j\in[n]$, each piece of~$\mathcal{P}_i$ has a positive-length overlap with both pieces of~$\mathcal{P}_{j}$ from the same cycle.
This can be attained, for example, by letting the two pieces of~$\mathcal{P}_1$ take up half of each cycle, and for each $i\in[n]\setminus\{1\}$, the two pieces of $\mathcal{P}_i$ in the same cycle are obtained by shifting the two pieces of $\mathcal{P}_{i-1}$ clockwise by a small amount.

We claim that there is no collection of $n$~pairwise disjoint pieces $(X_1,\dots,X_n)$ such that $X_i \in \mathcal{P}_i$ for each $i\in[n]$.
Indeed, if such a collection exists, then by our construction, $X_1,\dots,X_n$ must all be from different cycles---however, this is impossible since there are only $r < n$ cycles.
Hence, by Proposition~\ref{prop:MMS-overlap}, we have $\mmsrank(G,n) \ge k+1$.
It follows that 
\begin{align*}
\mmsrank(G) 
&\ge k+1-n \\
&= r = \maxcycle(G),
\end{align*}
as desired.
\end{proof}

\citet{ErdosPo65} proved that for any graph~$G$, if $\maxcycle(G) = k$, then $\fvsnum(G) \in O(k\log k)$.
Combined with our \Cref{thm:lower-maxcycle} and the upper bound of Elkind et al.~(2021), this leaves a gap that is at most logarithmic for $\mmsrank(G)$.
Furthermore, \citet{DingXuZa03} showed that if a graph~$G$ does not contain certain forbidden structures,\footnote{These forbidden structures include a wheel, an odd ring, and the complete bipartite graph $K_{3,3}$; we refer to the paper of \citet{DingXuZa03} for their definitions.
Ding et al.~also showed a stronger statement that if a graph~$G$ does not contain these structures, then every induced subgraph~$H$ of~$G$ also has $\fvsnum(H) = \maxcycle(H)$.
} then $\fvsnum(G) = \maxcycle(G)$.
Since all of these forbidden structures contain cycles that share an edge, we obtain the following theorem.

\begin{theorem}
\label{thm:cycle-edge}
Suppose that in a graph~$G$, no two cycles share an edge.
Then, $\mmsrank(G) = \fvsnum(G)$.
\end{theorem}

\Cref{thm:cycle-edge} exhibits a large class of graphs for which $\mmsrank(G) = \fvsnum(G)$, significantly extending the classes of forests and cycles shown by Elkind et al.~(2021) to satisfy this property.
In particular, our class includes all \emph{cactus graphs}, which are graphs such that any two cycles share at most one vertex.\footnote{Other classes, such as planar graphs, have a constant gap between $\fvsnum$ and $\maxcycle$ \citep{ChappellGiHa14}.}

\begin{corollary}
\label{cor:cactus}
For every cactus graph~$G$, it holds that $\mmsrank(G) = \fvsnum(G)$.
\end{corollary}

\subsection{Upper Bound: Two Agents}
\label{sec:upper-two}

For any graph~$G$ satisfying the condition in \Cref{thm:cycle-edge}, we know that the inequality $\mmsrank(G,n) \le n + \fvsnum(G)$ holds for every~$n$ and is moreover tight for some~$n$.
Nevertheless, it remains possible that the inequality is far from tight for other~$n$.
We show next that this can happen even in the basic case of $n = 2$, by deriving an upper bound on $\mmsrank(G,2)$ in terms of the number of edges.
Before we state the bound, we prove the following simple but useful lemma.
Recall the definition of an edge piece from \Cref{sec:prelim}.

\begin{lemma}
\label{lem:edge-overlap}
Let $k,r$ be positive integers, and let $\mathbf{P} = (\mathcal{P}_1,\dots,\mathcal{P}_r)$ be a collection of $k$-partitions of a graph~$G$.
Suppose that some partition in $\mathbf{P}$ contains an edge piece.
Then, there exists an edge piece $X$ from some partition in~$\mathbf{P}$ such that for any partition $\mathcal{P}_{i}$ in $\mathbf{P}$, the piece~$X$ overlaps at most two pieces from $\mathcal{P}_{i}$.
\end{lemma}

\begin{proof}
Let $X$ be an edge piece from some partition in $\mathbf{P}$.
As $X$ consists of a single interval, if $X$ overlaps three or more pieces from some partition $\mathcal{P}_{i}$, then there must exist an edge piece~$Y\in \mathcal{P}_{i}$ that is a strict subinterval of~$X$ (possibly with only endpoint(s) of $X$ removed).
Since the number of pieces across all partitions in $\mathbf{P}$ is finite, by repeatedly applying the same argument, we find that there must exist an edge piece~$Z$ from some partition in~$\mathbf{P}$ such that $Z$ does not contain any other edge piece from any partition in $\mathbf{P}$ as a strict subinterval.
For any partition $\mathcal{P}_{j}$ in $\mathbf{P}$, the piece~$Z$ can overlap at most two pieces from~$\mathcal{P}_{j}$.
\end{proof}

\begin{theorem}
\label{thm:two-upper-edge}
For any graph $G = (V,E)$, it holds that $\mmsrank(G,2) \le \lceil \sqrt{|E|} \rceil + 1$.
\end{theorem}

\begin{proof}
If $|E| = 1$, then $G$ is a forest, which has a feedback vertex set number of~$0$.
Hence, from the upper bound of Elkind et al.~(2021), we have $\mmsrank(G,2) \le 2 = \lceil \sqrt{|E|} \rceil + 1$.
Assume from now on that $|E| \ge 2$, and let $k \coloneqq \lceil \sqrt{|E|} \rceil + 1 \ge 3$.

Consider two agents with arbitrary valuation functions, and let $\mathcal{P}_1,\mathcal{P}_2$ be their $1$-out-of-$k$ MMS partitions.
It suffices to show that there exist disjoint pieces $X_1,X_2$ such that $X_i\in \mathcal{P}_i$ for each $i\in[2]$.
Suppose first that there is an edge piece in one of the partitions.
By Lemma~\ref{lem:edge-overlap}, there is an edge piece $X$, say from~$\mathcal{P}_1$, that overlaps at most two pieces from~$\mathcal{P}_2$.
Since $k \ge 3$, the piece~$X$ has an empty intersection with at least one piece from~$\mathcal{P}_2$.

Suppose from now on that neither $\mathcal{P}_1$ nor $\mathcal{P}_2$ contains an edge piece.
When pieces $X\in\mathcal{P}_1$ and $Y\in\mathcal{P}_2$ have a nonempty intersection, either (i) they share a vertex, or (ii) they do not share a vertex but share an interval of an edge $\{x,y\}$, where $x\in\vertices{X}$ and $y\in\vertices{Y}$.
Each edge can provide an intersection of type~(ii) for only one pair of pieces; similarly, each vertex can provide an intersection of type~(i) for only one pair of pieces.
Thus, the number of pairs $(X,Y)\in \mathcal{P}_1\times \mathcal{P}_2$ with a nonempty intersection is at most $|E| + |V|$.
However, observe that if a piece in~$\mathcal{P}_1$ contains $r$~vertices for some $r\ge 1$, then it entirely contains at least $r-1$ edges (along with the vertices incident to them), and these edges cannot provide an intersection of type~(ii) for any pair of pieces.
Moreover, if a vertex is not contained in any piece from~$\mathcal{P}_1$, it cannot provide an intersection of type~(i).
Since $\mathcal{P}_1$ is a $k$-partition, the number of pairs $(X,Y)\in\mathcal{P}_1\times\mathcal{P}_2$ with a nonempty intersection is therefore at most $(|E|+|V|) - |V| + k = |E|+k$.

If some pair $X\in\mathcal{P}_1$ and $Y\in\mathcal{P}_2$ have an empty intersection, we are done.
Suppose for contradiction that no such pair exists, so the intersection of each of the $k^2$ pairs in $\mathcal{P}_1\times\mathcal{P}_2$ is nonempty.
Since $\mathcal{P}_1,\mathcal{P}_2$ are $k$-partitions, from the previous paragraph, we must have $k^2 \le |E|+k$.
Letting $s \coloneqq \lceil\sqrt{|E|}\rceil = k-1$, we have
\begin{align*}
k^2 - k 
= (s+1)^2 - (s+1)
= s^2 + s
> s^2 \ge |E|,
\end{align*}
so $k^2 > |E|+k$.
This yields the desired contradiction.
\end{proof}

For some graphs~$G$, \Cref{thm:two-upper-edge} yields a significant improvement upon the bound $\fvsnum(G) + 2$ obtained by Elkind et al.~(2021).
For example, consider the graph~$G$ consisting of a series of $r$ triangles, where each triangle shares a vertex with the previous triangle, for some positive integer~$r$.
While $\fvsnum(G) + 2 \ge r/2 + 2$, the number of edges in~$G$ is only $3r$, so $\lceil\sqrt{|E|}\rceil + 1 = \lceil\sqrt{3r}\rceil + 1$.

\subsection{Complete Graphs}
\label{sec:complete-graphs}

Next, we consider the case of complete graphs.
Recall that $K_m$ denotes a complete graph with $m$~vertices.
Not only is this a natural class of graphs to study, but by Proposition~\ref{prop:monotonicity}, any upper bound on $\mmsrank(K_m,n)$ also translates to an upper bound on $\mmsrank(G,n')$ whenever $G$ is a graph with at most $m$ vertices and $n'\le n$.
We also remark that in the ``dual model'' of allocating indivisible goods corresponding to vertices of a graph \citep{BouveretCeEl17,BiloCaFl22}, the case of a complete graph corresponds to the unconstrained case without any graph.
By contrast, in graphical cake cutting, the constraints that emerge when allocating a complete graph are interesting in their own right.

In the following, we shall determine the exact value of $\mmsrank(K_m,2)$.
For the upper bound, we derive a series of lemmas concerning scenarios in which a disjoint pair of pieces is guaranteed to exist.

\begin{lemma}
\label{lem:two-disjoint-1}
Let $G$ be any graph and $k\ge 1$.   
Let $\mathcal{P}_1, \mathcal{P}_2$ be $k$-partitions of~$G$, and $A_1\in\mathcal{P}_1$ and $A_2\in\mathcal{P}_2$ be pieces such that $|\vertices{A_1}|,|\vertices{A_2}| \ge 2$.
Suppose that there exist pieces $Y_1,\dots,Y_r\in\mathcal{P}_1$ and $Z_1,\dots,Z_s\in\mathcal{P}_2$ such that
\begin{enumerate}[(i)]
\item $|\vertices{Y_\ell}| = 1$ for each $\ell\in [r]$;
\item $|\vertices{Z_\ell}| = 1$ for each $\ell\in [s]$;
\item $\cup_{\ell\in[r]}\vertices{Y_\ell} = \vertices{A_2}$;
\item $\cup_{\ell\in[s]}\vertices{Z_\ell} = \vertices{A_1}$.
\end{enumerate}
Then, there exist pieces $X_1\in\mathcal{P}_1$ and $X_2\in\mathcal{P}_2$ such that $X_1$ and $X_2$ are disjoint.
\end{lemma}

\begin{lemma}
\label{lem:two-disjoint-2}
Let $G = (V,E)$ be a graph with $|V| \ge 3$, let $k = \lceil |V|/2\rceil + 1$, and let $\mathcal{P}_1, \mathcal{P}_2$ be $k$-partitions of~$G$.
Suppose that vertex $x\in V$ and pieces $Y\in\mathcal{P}_1$ and $Z\in\mathcal{P}_2$ are such that $\vertices{Y} = \vertices{Z} = \{x\}$.
Then, there exist pieces $X_1\in\mathcal{P}_1$ and $X_2\in\mathcal{P}_2$ such that $X_1$ and $X_2$ are disjoint.
\end{lemma}

\begin{lemma}
\label{lem:two-disjoint-3}
Let $G = (V,E)$ be a graph, let $k = \lfloor 2|V|/3\rfloor + 1$, and let $\mathcal{P}_1,\mathcal{P}_2$ be $k$-partitions of~$G$.
Then, there exist pieces $X_1\in\mathcal{P}_1$ and $X_2\in\mathcal{P}_2$ such that $X_1$ and $X_2$ are disjoint.
\end{lemma}

\begin{proof}
If $|V| = 2$, then $k = 2$ and the result is straightforward.
Assume from now on that $|V| \ge 3$, so $k\ge 3$.
If either $\mathcal{P}_1$ or $\mathcal{P}_2$ contains an edge piece, the claim holds by Lemma~\ref{lem:edge-overlap}.
Hence, assume that neither $\mathcal{P}_1$ nor $\mathcal{P}_2$ contains an edge piece.
This means that every piece in $\mathcal{P}_1$ or $\mathcal{P}_2$ contains at least one vertex.
For notational convenience, let $m = |V|$.

For each $\ell\in[2]$, let $q_\ell$ and $t_\ell$ be the number of singleton\footnote{Recall the definition of a singleton piece from \Cref{sec:prelim}.} and non-singleton pieces in $\mathcal{P}_\ell$, respectively, so $q_\ell + t_\ell = k$.
Since each non-singleton piece contains at least two vertices, we have $q_\ell + 2t_\ell \le m$.
Substituting $t_\ell = k - q_\ell$, we get $q_\ell \ge 2k-m$.

Suppose that there are singleton pieces $Y_1\in\mathcal{P}_1$ and $Y_2\in\mathcal{P}_2$ with $\vertices{Y_1} = \vertices{Y_2}$.
Since $\lceil m/2\rceil + 1 \le \lfloor 2m/3\rfloor + 1$ for any $m\ge 3$, by Lemma~\ref{lem:two-disjoint-2}, there exist pieces $X_1\in\mathcal{P}_1$ and $X_2\in\mathcal{P}_2$ such that $X_1$ and $X_2$ are disjoint.
Therefore, assume from now on that no such pieces $Y_1,Y_2$ exist.
We will show that the following two conditions hold:
\begin{enumerate}[(i)]
\item there exist a non-singleton piece $A_1\in\mathcal{P}_1$ and singleton pieces $Z_1,\dots,Z_s \in \mathcal{P}_2$ such that $\cup_{\ell\in[s]}\vertices{Z_\ell} = \vertices{A_1}$;
\item there exist a non-singleton piece $A_2\in\mathcal{P}_2$ and singleton pieces $Y_1,\dots,Y_r \in \mathcal{P}_1$ such that $\cup_{\ell\in[r]}\vertices{Y_\ell} = \vertices{A_2}$.
\end{enumerate}
Once these conditions hold, the desired result immediately follows from Lemma~\ref{lem:two-disjoint-1}.

Suppose for contradiction that (i) or (ii) does not hold.
Assume that (i) does not hold; the argument when (ii) does not hold is analogous.
When (i) does not hold, every non-singleton piece in $\mathcal{P}_1$ contains a vertex that is either contained in a non-singleton piece of~$\mathcal{P}_2$ or not contained in any piece of~$\mathcal{P}_2$.
Since there does not exist a singleton piece in $\mathcal{P}_1$ whose vertex is contained in a singleton piece of~$\mathcal{P}_2$ by our earlier assumption, there exist at least $q_1+t_1$ vertices that are contained either in a non-singleton piece of~$\mathcal{P}_2$ or in no piece of~$\mathcal{P}_2$.
Thus, we must have $m - q_2 \ge q_1 + t_1 = k$, so $q_2 \le m-k$.
Since $q_2 \ge 2k-m$ from our earlier observation, it holds that $m-k \ge 2k-m$, that is, $k \le 2m/3$.
However, this contradicts the definition $k = \lfloor 2m/3\rfloor + 1$.
\end{proof}

Lemma~\ref{lem:two-disjoint-3} yields an upper bound on the value of $\mmsrank(K_m,2)$.
We complement this with a matching lower bound to obtain the following theorem.

\begin{theorem}
\label{thm:complete-graph-two}
For any positive integer $m\ge 2$, it holds that $\mmsrank(K_m,2) = \lfloor 2m/3\rfloor + 1$.
\end{theorem}

Combining \Cref{thm:complete-graph-two} with Proposition~\ref{prop:MMS-overlap} yields the following general bound.
\begin{corollary}
\label{cor:two-upper-vertex}
For any graph $G = (V,E)$, it holds that $\mmsrank(G,2) \le \lfloor 2|V|/3\rfloor + 1$. 
\end{corollary}
Since $|E| \approx |V|^2/2$ for dense graphs and $2/3 < 1/\sqrt{2} \approx 0.71$, this bound improves upon that given by \Cref{thm:two-upper-edge} for such graphs.

Determining the value of $\mmsrank(K_m, n)$ for all $n$ remains an interesting question.
We next establish the value of  $\mmsrank(K_4, 3)$.

\begin{proposition}
\label{prop:K4}
$\mmsrank(K_4,3) = 5$.
\end{proposition}

Since $\fvsnum(K_4) = 2$, Propositions~\ref{prop:FVSnum} and \ref{prop:K4} imply that $\mmsrank(K_4) = 2$ as well.
Therefore, this provides another example of a graph whose $\mmsrank$ and $\fvsnum$ coincide (cf.~\Cref{thm:cycle-edge}).

We also present a lower bound on $\mmsrank(K_m)$.
In light of the prior upper bound $\mmsrank(K_m) \le \fvsnum(K_m) = m-2$ of Elkind et al.~(2021), our bound is tight up to an additive logarithmic factor.

\begin{theorem}
\label{thm:Km-lower}
For any positive integer $m\ge 3$, it holds that $\mmsrank(K_m) \ge m - \lceil \log_2 m \rceil$.
\end{theorem}

\subsection{Treewidth}
\label{sec:treewidth}

In this section, we bound $\mmsrank$ in terms of \emph{treewidth}, an important graph parameter.
We provide the definition below for completeness, and remark here that treewidth is commonly used as a parameter when designing graph algorithms, including for fair division and other social choice problems \citep{Peters16,DeligkasEiGa21,DeligkasEiGa26,BoehmerKoNi23,Madathil23}.

\begin{definition}
A \emph{tree decomposition} of a graph $G = (V,E)$ is given by a pair $(T,\mathcal{V})$, where $T$ is a tree such that each node\footnote{We use the term \emph{node} for a vertex of $T$ to avoid confusion with vertices of~$G$.
We also refer to the tree~$T$ and the set of its vertices interchangeably.} $t\in T$ is associated with a subset of vertices $V_t\subseteq V$, and $\mathcal{V} = (V_t)_{t\in T}$.
Each subset $V_t$ is called a \emph{bag}.
The bags in $\mathcal{V}$ must satisfy the following properties.
\begin{enumerate}[(i)]
\item $\bigcup_{t\in T}V_t = V$.
\item For every edge $\{x,y\}\in E$, there exists $t\in T$ such that both $x$ and $y$ belong to $V_t$.
\item For each vertex $x\in V$, if $x\in V_{t_1}$ and $x\in V_{t_2}$ for some $t_1,t_2\in T$, then $x\in V_t$ for every node~$t$ on the (unique) path between $t_1$ and $t_2$.
In other words, the nodes whose bags contain~$x$ form a connected subtree of~$T$.
\end{enumerate}
The \emph{width} of a tree decomposition is $\max_{t\in T}|V_t| - 1$.
The \emph{treewidth} of a graph~$G$, denoted by $\tw(G)$, is the minimum width among all tree decompositions of~$G$.
\end{definition}
The treewidth of any tree with at least two vertices is~$1$, as we can create a bag corresponding to each edge of the tree.
At the other extreme, for any~$m$, the treewidth of a complete graph $K_m$ is $m-1$.
The following theorem provides an upper bound for $\mmsrank$ in terms of treewidth.

\begin{theorem}
\label{thm:treewidth-upper}
For any graph~$G$ and any~$n\ge 1$, it holds that $\mmsrank(G,n) \le (n-1)\tw(G) + n$.
\end{theorem}

Like \Cref{thm:two-upper-edge}, this theorem notably improves upon the bound of $\fvsnum(G) + n$ by Elkind et al.~(2021) for certain graphs~$G$.
For example, suppose $G$ consists of a series of $r$ triangles for some positive integer~$r$, where each triangle shares a vertex with the previous triangle.
Then, $\fvsnum(G) \ge r/2$ but $\tw(G) = 2$, so the bound in \Cref{thm:treewidth-upper} is stronger whenever $r > 4(n-1)$.

Towards establishing \Cref{thm:treewidth-upper}, we prove the following key lemma.

\begin{lemma}
\label{lem:treewidth-remove}
Let $r$ and $k$ be positive integers, and let $\mathbf{P} = (\mathcal{P}_1,\dots,\mathcal{P}_r)$ be a collection of $k$-partitions of a graph $G$ such that none of these $k$-partitions contains an edge piece.
Then, there exists a piece $X\in \mathcal{P}_i$ for some $i\in[r]$ such that $X$ overlaps at most $\tw(G)+1$ pieces of $\mathcal{P}_j$ for each $j\in[r]$.
\end{lemma}

The proof of \Cref{thm:treewidth-upper} proceeds by induction on~$n$.
The case where there exists an edge piece in some agent's partition is handled by Lemma~\ref{lem:edge-overlap}, while the remaining case is addressed using
Lemma~\ref{lem:treewidth-remove}.

Next, we prove that the bound in \Cref{thm:treewidth-upper} is already the best possible as a function of $\tw(G)$ and $n$.
In particular, for each treewidth $s \ge 2$ and each number of agents $n$, there exists an instance for which this bound is tight.
Note that the bound is \emph{not} tight for treewidth $s = 1$, as the graph~$G$ is then a tree and $\mmsrank(G,n) = n$ instead of $2n-1$.

\begin{proposition}
\label{prop:treewidth-lower}
For each $s\ge 2$ and $n\ge 1$, there exists a graph~$G$ such that $\tw(G) = s$ and $\mmsrank(G,n) = (n-1)\tw(G) + n$.
\end{proposition}

The graph used for the proof of Proposition~\ref{prop:treewidth-lower} consists of $n-1$ copies of a graph obtained from $K_{s+1}$ by adding, for each edge, two edges that mimic a parallel edge of it.

\section{Conclusion and Future Work}

In this paper, we have investigated ordinal maximin guarantees in graphical cake cutting.
For additive valuations, we showed that a maximin share (MMS) allocation does not always exist, thereby resolving a question posed by Elkind et al.~(2021).
For arbitrary monotone valuations, we derived several bounds on the achievable MMS guarantees, including in terms of the number of edges, the maximum number of disjoint cycles, and the treewidth.
We also established the tightness of these bounds for various graph classes.

While our results have advanced the understanding of fairness via ordinal MMS in graphical cake cutting, more work remains to be done to obtain a complete understanding of this intriguing topic.
For example, one could try to obtain an exact bound for complete graphs and any number of agents---given that our proof for two agents is already far from trivial, this may well be a challenging task.
Another direction is to identify further graph classes or structural parameters that admit meaningful MMS guarantees.
Finally, it would be interesting to explore ordinal MMS in the model of \emph{indivisible goods} on a graph, possibly with nonadditive valuations.
While a number of papers have examined MMS in this model, they commonly focused on \emph{cardinal} MMS and assumed additive valuations \citep{BouveretCeEl17,LoncTr20,BeiIgLu22,BlazejDeLo25}.
We are optimistic that the techniques developed in this paper will prove useful in the setting of indivisible goods as well.

\section*{Acknowledgments}

This work was partially supported by the Ministry of Education, Singapore, under its Academic Research Fund Tier~1 (RG25/26) and the Academic Research Fund Tier~1 (FY 2026) grant number 251RES2604, and by an NUS Start-up Grant.
We thank the anonymous reviewers for their valuable comments.

\bibliography{aaai2027}

\appendix

\section{Omitted Proofs}
\label{app:omitted}

\subsection*{Proof of Proposition~\ref{prop:additive-two}}

Consider two agents with additive valuations.
We shall adapt the well-known \emph{cut-and-choose} protocol.
Let agent~$1$ propose her ($1$-out-of-$2$) MMS partition.

Assume first that both parts of this partition belong to the same component of~$G$.
If agent~$2$'s MMS partition has at least one part in a different component, he can take that entire component and let agent~$1$ take the component containing her parts.
Else, agent~$2$'s partition also has both parts in the same component as agent~$1$'s partition.
In this case, agent~$2$ first expands the two parts of agent~$1$'s partition in such a way that they together cover the entire component---this is possible because the component is connected---then chooses the part that he prefers, breaking ties arbitrarily.
Agent~$1$ receives the remaining part.
By additivity, agent~$2$ receives value at least half of his value for this component, and therefore at least his MMS.

Assume now that the two parts of agent~$1$'s partition belong to different components of~$G$.
In this case, agent~$2$ can take an arbitrary component containing at least one of his parts.
Indeed, this still leaves agent~$1$ with a component containing at least one of her parts, which gives her a value of at least her MMS.

\subsection*{Proof of Proposition~\ref{prop:MMS-overlap}}

We prove the implications in cyclic order (i) $\Rightarrow$ (iii) $\Rightarrow$ (ii) $\Rightarrow$ (i).

\underline{(i) $\Rightarrow$ (iii)}:
Assume that $\mmsrank(G,n) > k$.
This means that there exist valuation functions $v_1,\dots,v_n$ of $n$~agents such that no $1$-out-of-$k$ MMS allocation exists.
For each $i\in N$, let $\mathcal{P}_i$ be a $1$-out-of-$k$ partition of agent~$i$.
If there is a collection of $n$~pairwise disjoint pieces $(X_1,\dots,X_n)$ such that $X_i \in \mathcal{P}_i$ for each $i\in N$, then this collection would form a $1$-out-of-$k$ MMS allocation, a contradiction.
Hence, (iii) is satisfied.

\underline{(ii) $\Rightarrow$ (i)}:
Assume that a collection $(\mathcal{P}_1,\dots,\mathcal{P}_n)$ exists as described in~(ii).
If some $\mathcal{P}_i$ contains a part of length zero, we may replace $\mathcal{P}_i$ by an arbitrary partition such that every part has positive length: if some $(X_1,\dots,X_n)$ satisfies the condition in~(ii) for the new collection, it would do so for the original collection as well.
Assume therefore that no~$\mathcal{P}_i$ contains a part of length zero.
Let $v_1,\dots,v_n$ be valuation functions of $n$~agents such that for each $i\in N$ and any piece~$X$, the value $v_i(X)$ is defined as the maximum fraction overlap between $X$ and any part $Y\in \mathcal{P}_i$, that is,
\begin{align*}
v_i(X) \coloneqq \max_{Y \in \mathcal{P}_i} \frac{\length{X\cap Y}}{\length{Y}}.
\end{align*}
In particular, it always holds that $v_i(X)\le 1$.
Clearly, each $v_i$ is nonnegative, monotone, and continuous.
For each $i\in N$, we have $\ordmms{G}{i}{k} = 1$ due to the partition~$\mathcal{P}_i$.
Now, suppose for contradiction that $\mmsrank(G,n)\le k$, which means that a $1$-out-of-$k$ MMS allocation $(A_1,\dots,A_n)$ exists for the $n$~agents.
By definition of $v_1,\dots,v_n$, for each $i\in N$, the piece~$A_i$ has a full-length overlap with some part of the partition~$\mathcal{P}_i$.
However, this implies that a collection of $n$~pairwise disjoint pieces with the property described in~(ii) exists, a contradiction.
Therefore, $\mmsrank(G,n) > k$.

\underline{(iii) $\Rightarrow$ (ii)}:
Assume that a collection $\mathbf{P} = (\mathcal{P}_1,\dots,\mathcal{P}_n)$ exists as described in~(iii); we will construct a collection $\mathbf{P}' = (\mathcal{P}'_1,\dots,\mathcal{P}'_n)$ satisfying (ii).
Transform $G$ into a graph~$G'$ as follows: for each endpoint of any piece in $\mathbf{P}$ that is not a vertex of~$G$, introduce a new vertex at this point.
In particular, for any piece $X$ in $\mathbf{P}$ and any edge of $G'$, it holds that $X$ contains the interior of the edge either in its entirety or not at all.
While $G$ and $G'$ are equivalent in our model, it will be more convenient to describe our argument with respect to~$G'$.

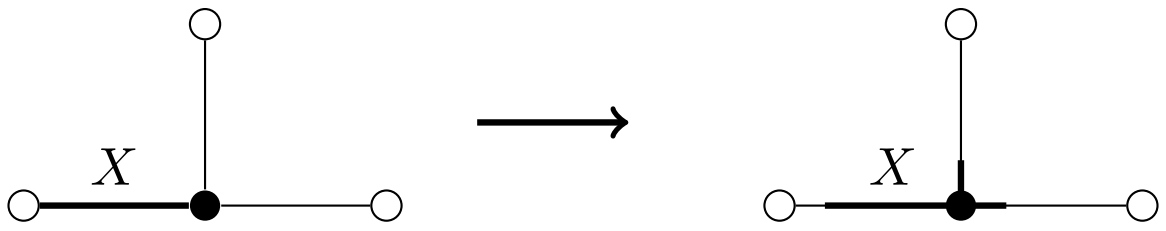
\begin{figure}
    \centering
    \begin{tikzpicture}
        \draw[every node/.append style={fill=black, circle, inner sep=0, minimum width=2mm}]
            (0, 1.2) node[fill=white, draw=black] (u1) {}
            (1.2, 1.2) node (u2) {}
            (2.4, 1.2) node[fill=white, draw=black] (u3) {}
            (1.2, 2.4) node[fill=white, draw=black] (u4) {}
            ;

        \draw
            (u1) edge[very thick] node[midway, above] {$X$} (u2)
            (u2) edge (u3)
            (u2) edge (u4)
            ;
            
        \draw[every node/.append style={fill=black, circle, inner sep=0, minimum width=2mm}]
            (5, 1.2) node[fill=white, draw=black] (u1) {}
            (6.2, 1.2) node (u2) {}
            (7.4, 1.2) node[fill=white, draw=black] (u3) {}
            (6.2, 2.4) node[fill=white, draw=black] (u4) {}
            ;

        \draw
            (u1) edge (u2)
            (u2) edge (u3)
            (u2) edge (u4)
            (5.3, 1.2) edge[very thick] node[midway, above] {$X$} (6.2, 1.2)
            (6.2, 1.2) edge[very thick] (6.5, 1.2)
            (6.2, 1.2) edge[very thick] (6.2, 1.5)
            ;

        \draw[very thick, ->] (3, 1.75) to (4, 1.75);
    \end{tikzpicture}
    \caption{Example of the transformation used in the proof of Proposition~\ref{prop:MMS-overlap}.
    The piece~$X$ is shown in bold.
    After the transformation, the three non-vertex endpoints of~$X$ are not included in~$X$.}
    \label{fig:mmsrank-transformation}
\end{figure}

Suppose without loss of generality that each edge of $G'$ has length~$1$.
We construct the collection $\mathbf{P}'$ as follows.
Whenever a piece $X$ in $\mathbf{P}$ contains a vertex~$x$ of $G'$, for every edge emanating from~$x$, we add to $X$ an open interval of length~$0.1$ adjacent to $x$ on this edge (if this interval is not already contained in~$X$).
Conversely, whenever a piece $X$ contains the interior of an edge adjacent to $x$ but not $x$ itself, we remove the half-open interval of length $0.1$ adjacent to~$x$ from $X$.
See \Cref{fig:mmsrank-transformation} for an illustration.
Call the resulting $k$-partitions $\mathcal{P}'_1, \dots, \mathcal{P}'_n$; note that our construction ensures that the pieces in $\mathcal{P}'_i$ remain pairwise disjoint for every $i\in N$.

We claim that $\mathbf{P}' = (\mathcal{P}'_1, \dots, \mathcal{P}'_n)$ satisfies (ii).
Assume for contradiction that there exist pairwise disjoint pieces $X'_1,\dots,X'_n$ such that for each $i\in N$, the piece $X'_i$ has a full-length overlap with a part $Y'_i \in \mathcal{P}'_i$.
Let $Y_i \in \mathcal{P}_i$ be the corresponding original part for each~$i$.
By (iii), $Y_j$ and~$Y_\ell$ overlap for some $j,\ell\in N$.
We claim that $Y'_j$ and $Y'_\ell$ must have a positive-length intersection.
If $Y_j$ and $Y_\ell$ share a vertex~$x$, then $Y'_j$ and $Y'_\ell$ both contain intervals of length~$0.1$ adjacent to~$x$.
Else, $Y_j$ and $Y_\ell$ share an interior point of an edge.
In this case, by construction of~$G'$, both $Y_j$ and $Y_\ell$ contain the entire interior of that edge, and so $Y'_j$ and $Y'_\ell$ contain the middle interval of length~$0.8$ of that edge.
Since $X'_j$ has a full-length overlap with~$Y'_j$, and likewise $X'_\ell$ with~$Y'_\ell$, the pieces $X'_j$ and $X'_\ell$ must overlap.
However, this contradicts the assumption that $X'_1,\dots,X'_n$ are pairwise disjoint.
Therefore, $\mathbf{P}'$ satisfies~(ii), as desired.

\subsection*{Proof of Proposition~\ref{prop:monotonicity}}

Since $G$ is a minor of~$G'$, we can obtain $G'$ from~$G$ by performing a series of operations chosen from the following three types.
\begin{enumerate}[(i)]
\item Inserting a new vertex~$x$.
\item Inserting a new edge $\{x,y\}$.
\item Splitting a vertex~$x$ into two vertices, $x_1$ and $x_2$, connected by an edge $\{x_1,x_2\}$.
Each existing edge $\{x,y\}$ for some other vertex~$y$ is replaced by one edge chosen from $\{x_1,y\}$ and $\{x_2,y\}$.
\end{enumerate}
Thus, either $G = G'$, or there exists a series of graphs $G = G_0, G_1, \dots, G_r = G'$ for some $r\ge 1$ such that for each $j\in[r]$, the graph~$G_j$ can be obtained from $G_{j-1}$ by performing an operation from (i)--(iii).
If $G = G'$, we trivially have $\mmsrank(G,n) \le \mmsrank(G',n)$.
Assume now that there exists a series of graphs as described.
To show that $\mmsrank(G,n) \le \mmsrank(G',n)$, it suffices to prove that whenever a graph $H'$ is obtained from $H$ by performing an operation from (i)--(iii), we have $\mmsrank(H,n) \le \mmsrank(H',n)$.

Let $k = \mmsrank(H,n) - 1$, so $\mmsrank(H,n) > k$.
By Proposition~\ref{prop:MMS-overlap}, there exists a collection $(\mathcal{P}_1,\dots,\mathcal{P}_n)$ of $k$-partitions of~$H$ for which there is no collection of $n$~pairwise disjoint pieces $(X_1,\dots,X_n)$ such that $X_i \in \mathcal{P}_i$ for each $i\in[n]$.
If $H'$ is obtained from~$H$ by an operation of type~(i) or (ii), then the same collection $(\mathcal{P}_1,\dots,\mathcal{P}_n)$ shows that $\mmsrank(H',n) > k$.

Suppose now that $H'$ is obtained from~$H$ by an operation of type~(iii).
For each $i\in[n]$, we obtain $\mathcal{P}'_i$ from $\mathcal{P}_i$ by modifying each piece $X\in\mathcal{P}_i$ in the following manner.
\begin{itemize}
\item If $X$ contains $x$, then add to $X$ the entire edge $\{x_1,x_2\}$, including the vertices $x_1,x_2$.
\item If $X$ contains an interval of an edge $\{x,y\}$ for some $y$, replace this interval with the corresponding interval of the edge $\{x_\ell,y\}$ that replaced $\{x,y\}$. 
\end{itemize}
Note that each resulting piece $X'\in\mathcal{P}'_i$ is also connected, and each $\mathcal{P}'_i$ remains a $k$-partition. 
Moreover, if two original pieces $X_i\in\mathcal{P}_i$ and $X_j\in\mathcal{P}_j$ overlap, then so do the new pieces $X'_i\in\mathcal{P}'_i$ and $X'_j\in\mathcal{P}'_j$.
Therefore, the collection $(\mathcal{P}'_1,\dots,\mathcal{P}'_n)$ shows that $\mmsrank(H',n) > k$, which implies that $\mmsrank(H',n) \ge \mmsrank(H,n)$.
As discussed earlier, it follows that $\mmsrank(G,n) \le \mmsrank(G',n)$.

Finally, it remains to show that $\mmsrank(G',n) \le \mmsrank(G',n')$.
To this end, it is sufficient to prove that for any graph~$H$ and any number of agents $n$, we have $\mmsrank(H,n) \le \mmsrank(H,n+1)$.
Let $k = \mmsrank(H,n) - 1$, so $\mmsrank(H,n) > k$.
Again, by Proposition~\ref{prop:MMS-overlap}, there exists a collection $(\mathcal{P}_1,\dots,\mathcal{P}_n)$ of $k$-partitions of~$H$ for which there is no collection of $n$~pairwise disjoint pieces $(X_1,\dots,X_n)$ such that $X_i \in \mathcal{P}_i$ for each $i\in[n]$.
Consider a collection $(\mathcal{P}_1,\dots,\mathcal{P}_n,\mathcal{P}_{n+1})$, where the $k$-partition $\mathcal{P}_{n+1}$ is chosen arbitrarily.
There also cannot exist a collection of $n+1$ pairwise disjoint pieces $(X_1,\dots,X_n,X_{n+1})$ such that $X_i\in\mathcal{P}_i$ for each $i\in [n+1]$.
Therefore, $\mmsrank(H,n+1) > k$.
It follows that $\mmsrank(H,n+1)\ge \mmsrank(H,n)$, completing the proof.

\subsection*{Proof of Lemma~\ref{lem:two-disjoint-1}}

Since $|\vertices{A_1}| \ge 2$ while $|\vertices{Y_\ell}| = 1$ for each $\ell\in[r]$, it holds that $A_1$ is different from all of $Y_1,\dots,Y_r$.
Also, since $A_1$ and $Y_1,\dots,Y_r$ are pieces in $\mathcal{P}_1$, we have that $\vertices{A_1}$ is disjoint from $\vertices{Y_\ell}$ for every $\ell\in[r]$.
By~(iii), we have $\vertices{A_1} \cap \vertices{A_2} = \emptyset$.
By (iii) and (iv), we have $\vertices{Y_\ell} \cap  \vertices{Z_{\ell'}} = \emptyset$ for all $\ell\in[r]$ and $\ell'\in[s]$.

Assume for contradiction that every piece of $\mathcal{P}_1$ overlaps every piece of $\mathcal{P}_2$.
This means that $A_1$ and $A_2$ must overlap.
Since $\vertices{A_1} \cap \vertices{A_2} = \emptyset$, the overlap must occur on some edge $\{y,z\}$ such that $z\in\vertices{A_1}$ and $y\in\vertices{A_2}$.
By (iii) and (iv), there exist $\ell\in[r]$ and $\ell'\in[s]$ such that $y\in \vertices{Y_\ell}$ and $z\in \vertices{Z_{\ell'}}$.
By (i) and (ii), we have $\{y\} = \vertices{Y_\ell}$ and $\{z\} = \vertices{Z_{\ell'}}$.
Since $Y_\ell$ and $Z_{\ell'}$ overlap, this overlap must occur on the edge $\{y,z\}$ as well.
However, since $A_1$ and $Y_\ell$ are disjoint, and $A_2$ and $Z_{\ell'}$ are also disjoint, such an overlap cannot occur.
This yields the desired contradiction.

\subsection*{Proof of Lemma~\ref{lem:two-disjoint-2}}

Note that $k\ge 3$, so if either $\mathcal{P}_1$ or $\mathcal{P}_2$ contains an edge piece, the claim holds by Lemma~\ref{lem:edge-overlap}. 
Assume from now on that neither $\mathcal{P}_1$ nor $\mathcal{P}_2$ contains an edge piece.

Consider the edges connecting $x$ to other vertices of~$G$.
Each such edge allows either $Y$ or $Z$ to overlap at most one piece in $\mathcal{P}_2$ or $\mathcal{P}_1$, respectively.
Since there are at most $|V|-1$ such edges, $Y$ and $Z$ may together overlap at most $|V|-1$ pieces in $\mathcal{P}_2$ and $\mathcal{P}_1$ (excluding $Z$ and $Y$ themselves), respectively.
Now, the total number of pieces in $\mathcal{P}_1$ and $\mathcal{P}_2$ besides $Y$ and $Z$ is $2k-2 \ge |V| > |V|-1$.
Hence, there exists either a piece $Y'\in\mathcal{P}_1$ such that $Y'$ and $Z$ are disjoint, or a piece $Z'\in\mathcal{P}_2$ such that $Y$ and $Z'$ are disjoint.

\subsection*{Proof of \Cref{thm:complete-graph-two}}

By Lemma~\ref{lem:two-disjoint-3} applied to the graph $K_m$, we have $\mmsrank(K_m,2) \le \lfloor 2m/3\rfloor + 1$.
We will show that $\mmsrank(K_m,2) \ge \lfloor 2m/3\rfloor + 1$ also holds.
By Proposition~\ref{prop:MMS-overlap}, it suffices to construct two $\lfloor 2m/3\rfloor$-partitions $\mathcal{P}_1, \mathcal{P}_2$ such that for any $X\in \mathcal{P}_1$ and $Y\in \mathcal{P}_2$, the pieces $X$ and $Y$ overlap.
If $m = 2$, we have $\lfloor 2m/3\rfloor = 1$, and the construction is trivial.
Hence, assume that $m = 3q+r$ for some positive integer $q$ and $r \in \{0,1,2\}$.

\begin{figure}
\centering

\begin{tikzpicture}[scale=2,
vertex/.style={circle,draw,fill=black,minimum size=6pt,inner sep=0pt}]
\coordinate (A) at (0,0);
\coordinate (B) at (1,0);
\coordinate (C) at (0.5,0.866); 

\coordinate (G) at ($(A)!1/3!(B)!1/3!(C)$);

\coordinate (Ai) at ($(G)!0.9!(A)+(0.013,0)$);
\coordinate (Bi) at ($(G)!0.9!(B)+(0.013,0)$);
\coordinate (Ci) at ($(G)!0.9!(C)+(0.013,0)$);
\coordinate (ABigapL) at ($(Ai)!0.46!(Bi)$);
\coordinate (ABigapR) at ($(Ai)!0.54!(Bi)$);
\coordinate (BCigapL) at ($(Bi)!0.71!(Ci)$);
\coordinate (BCigapR) at ($(Bi)!0.79!(Ci)$);

\coordinate (Ao) at ($(G)!1.1!(A)-(0.012,0)$);
\coordinate (Bo) at ($(G)!1.1!(B)-(0.012,0)$);
\coordinate (Co) at ($(G)!1.1!(C)-(0.012,0)$);
\coordinate (CAogapL) at ($(Co)!0.46!(Ao)$);
\coordinate (CAogapR) at ($(Co)!0.54!(Ao)$);
\coordinate (CBogapL) at ($(Co)!0.71!(Bo)$);
\coordinate (CBogapR) at ($(Co)!0.79!(Bo)$);

\draw (Co) -- (CAogapL);
\draw (CAogapR) -- (Ao);
\draw (Co) -- (CBogapL);
\draw (CBogapR) -- (Bo);
\draw (Ao) -- (Bo);

\draw[thick] (Ai) -- (ABigapL);
\draw[thick] (ABigapR) -- (Bi);
\draw[thick] (Bi) -- (BCigapL);
\draw[thick] (BCigapR) -- (Ci);
\draw[thick] (Ci) -- (Ai);

\node[vertex,label=below:$a_i$] at (A) {};
\node[vertex,label={[yshift=2pt]below:$b_i$}] at (B) {};
\node[vertex,label=right:$c_i$] at (C) {};

\node at (0.42,0.35) {\small $X_{i,2}$};
\node at (0.7,0.15) {\small $X_{i,1}$};
\node at (0.87,0.55) {\small $Y_{i,1}$};
\node at (0.5,-0.17) {\small $Y_{i,2}$};
\end{tikzpicture}
\caption{Illustration of the pieces within group~$i$ in the proof of \Cref{thm:complete-graph-two}.
Pieces $X_{i,1}, X_{i,2}$ are shown as thick lines and $Y_{i,1}, Y_{i,2}$ as thin lines.
Note that these pieces are extended later in the proof.}
\label{fig:complete-graph-1}
\end{figure}
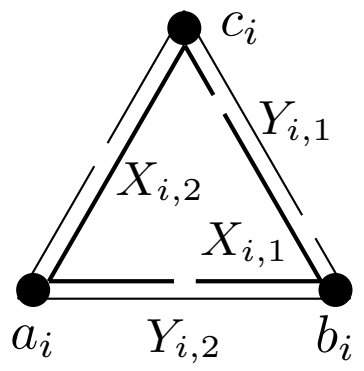

Divide the $m$ vertices into $q$ groups of three vertices each, with $r$ vertices left over.
For each $i\in [q]$, denote by $a_i, b_i, c_i$ the vertices in group~$i$.
To describe our construction, we will view each edge $\{x,y\}$ as an interval $[0,1]$, where the first-listed vertex~$x$ is identified with~$0$ and the second-listed vertex~$y$ is identified with~$1$.
We construct the pieces $X_{i,1}, X_{i,2}$ for $\mathcal{P}_1$ and $Y_{i,1}, Y_{i,2}$ for $\mathcal{P}_2$ as follows.
\begin{itemize}
\item The piece $X_{i,1}$ contains the subinterval $(1/2,1]$ of the edge $\{a_i,b_i\}$ along with the subinterval $[0,3/4)$ of the edge $\{b_i,c_i\}$.
The piece $X_{i,2}$ contains the subinterval $[0,1/2)$ of $\{a_i,b_i\}$, the subinterval $(3/4,1]$ of $\{b_i,c_i\}$, and the entire edge $\{a_i,c_i\}$.
These pieces are shown as thick lines in \Cref{fig:complete-graph-1}.
\item Similarly, the piece~$Y_{i,1}$ contains the subinterval $(1/2,1]$ of the edge $\{a_i,c_i\}$ along with the subinterval $[0,3/4)$ of the edge $\{c_i,b_i\}$.
The piece $Y_{i,2}$ contains the subinterval $[0,1/2)$ of $\{a_i,c_i\}$, the subinterval $(3/4,1]$ of $\{c_i,b_i\}$, and the entire edge $\{a_i,b_i\}$.
These pieces are shown as thin lines in \Cref{fig:complete-graph-1}.
\end{itemize}
It is clear that both $X_{i,1}$ and $X_{i,2}$ overlap both $Y_{i,1}$ and $Y_{i,2}$.

To ensure that the pieces from different groups $i$ and $j$ overlap, we extend these pieces with intervals from eight of the nine edges connecting the vertices in group~$i$ with the vertices in group~$j$.
Specifically, for any $i,j\in[q]$ with $i < j$, we allocate the eight edges in the following way.
\begin{itemize}
\item $\{a_i,a_j\}$: $[0,1/4)$ to $X_{i,2}$, $(1/4,1]$ to $X_{j,2}$; $[0,3/4)$ to $Y_{i,2}$, $(3/4,1]$ to $Y_{j,2}$.
\item $\{a_i,b_j\}$: $[0,1/4)$ to $X_{i,2}$, $(1/4,1]$ to $X_{j,1}$; $[0,3/4)$ to $Y_{i,2}$, $(3/4,1]$ to $Y_{j,2}$.
\item $\{a_i,c_j\}$: $[0,3/4)$ to $X_{i,2}$, $(3/4,1]$ to $X_{j,2}$; $[0,1/4)$ to $Y_{i,2}$, $(1/4,1]$ to $Y_{j,1}$.
\item $\{b_i,a_j\}$: $[0,3/4)$ to $X_{i,1}$, $(3/4,1]$ to $X_{j,2}$; $[0,1/4)$ to $Y_{i,2}$, $(1/4,1]$ to $Y_{j,2}$.
\item $\{b_i,c_j\}$: $[0,3/4)$ to $X_{i,1}$, $(3/4,1]$ to $X_{j,2}$; $[0,1/4)$ to $Y_{i,2}$, $(1/4,1]$ to $Y_{j,1}$.
\item $\{c_i,a_j\}$: $[0,3/4)$ to $X_{i,2}$, $(3/4,1]$ to $X_{j,2}$; $[0,1/4)$ to $Y_{i,1}$, $(1/4,1]$ to $Y_{j,2}$. 
\item $\{c_i,b_j\}$: $[0,1/4)$ to $X_{i,2}$, $(1/4,1]$ to $X_{j,1}$; $[0,3/4)$ to $Y_{i,1}$, $(3/4,1]$ to $Y_{j,2}$.
\item $\{c_i,c_j\}$: $[0,1/4)$ to $X_{i,2}$, $(1/4,1]$ to $X_{j,2}$; $[0,3/4)$ to $Y_{i,1}$, $(3/4,1]$ to $Y_{j,1}$.
\end{itemize}
One can check that the pieces $X_{i,1},X_{i,2},Y_{i,1},Y_{i,2}$ remain connected for each $i\in[q]$, and for any $i\ne j$, both $X_{i,1}$ and $X_{i,2}$ overlap both $Y_{j,1}$ and $Y_{j,2}$.

If $r \ne 2$, then $\lfloor 2m/3\rfloor = 2q$.
In this case, our construction together with Proposition~\ref{prop:MMS-overlap} already shows that $\mmsrank(K_m,2) \ge \lfloor 2m/3\rfloor + 1$.
Assume now that $r = 2$, so $\lfloor 2m/3\rfloor = 2q+1$.
We extend the partitions $\mathcal{P}_1,\mathcal{P}_2$ by one piece each.
Specifically, let $a_0$ and $b_0$ be the two unused vertices.
We create new pieces $X_0,Y_0$ for $\mathcal{P}_1,\mathcal{P}_2$, respectively, such that both $X_0$ and $Y_0$ contain the entirety of the edge $\{a_0,b_0\}$.
Moreover, for each $i\in[q]$, we append the following intervals to different pieces to ensure pairwise overlap between the new pieces and the pieces in group~$i$.
\begin{itemize}
\item $\{a_0,a_i\}$: $[0,1/4)$ to $X_0$, $(1/4,1]$ to $X_{i,2}$; $[0,3/4)$ to $Y_0$, $(3/4,1]$ to $Y_{i,2}$.
\item $\{a_0,c_i\}$: $[0,3/4)$ to $X_0$, $(3/4,1]$ to $X_{i,2}$; $[0,1/4)$ to $Y_0$, $(1/4,1]$ to $Y_{i,1}$.
\item $\{b_0,a_i\}$: $[0,3/4)$ to $X_0$, $(3/4,1]$ to $X_{i,2}$; $[0,1/4)$ to $Y_0$, $(1/4,1]$ to $Y_{i,2}$.
\item $\{b_0,b_i\}$: $[0,1/4)$ to $X_0$, $(1/4,1]$ to $X_{i,1}$; $[0,3/4)$ to $Y_0$, $(3/4,1]$ to $Y_{i,2}$.
\end{itemize}
Again, one can check that the pieces $X_0,Y_0$ as well as $X_{i,1},X_{i,2}$, $Y_{i,1},Y_{i,2}$ for each $i\in[q]$ remain connected, $X_0$ overlaps both $Y_{i,1}$ and $Y_{i,2}$, and $Y_0$ overlaps both $X_{i,1}$ and $X_{i,2}$.
This shows that $\mmsrank(K_m,2) \ge \lfloor 2m/3\rfloor + 1$ also holds when $r = 2$, completing the proof.

\subsection*{Proof of Proposition~\ref{prop:K4}}

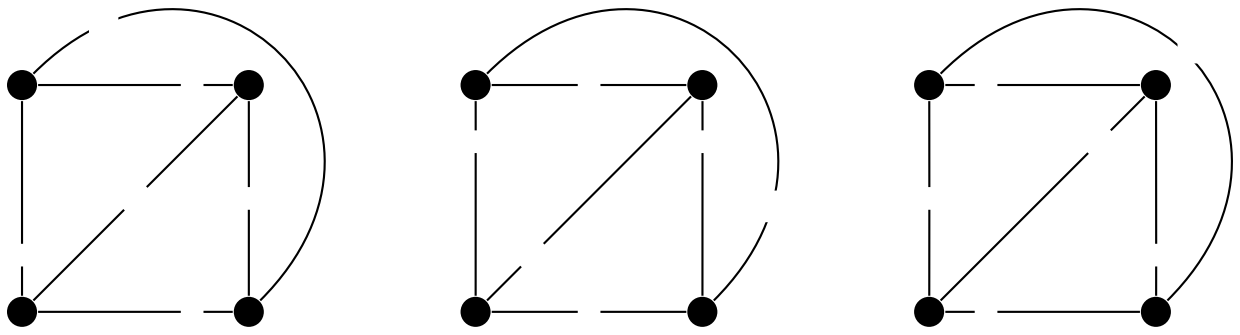
\begin{figure}
\centering
\begin{tikzpicture}[scale=1.5]


\node[circle, fill=black, inner sep=2pt] (A1) at (0,0) {};
\node[circle, fill=black, inner sep=2pt] (B1) at (1,0) {};
\node[circle, fill=black, inner sep=2pt] (C1) at (1,1) {};
\node[circle, fill=black, inner sep=2pt] (D1) at (0,1) {};

\coordinate (AB11) at ($(A1)!0.7!(B1)$);
\coordinate (AB12) at ($(A1)!0.8!(B1)$);
\coordinate (BC11) at ($(B1)!0.45!(C1)$);
\coordinate (BC12) at ($(B1)!0.55!(C1)$);
\coordinate (CD11) at ($(C1)!0.2!(D1)$);
\coordinate (CD12) at ($(C1)!0.3!(D1)$);
\coordinate (DA11) at ($(D1)!0.7!(A1)$);
\coordinate (DA12) at ($(D1)!0.8!(A1)$);
\coordinate (AC11) at ($(A1)!0.45!(C1)$);
\coordinate (AC12) at ($(A1)!0.55!(C1)$);

\draw (A1) -- (AB11);
\draw (AB12) -- (B1);
\draw (B1) -- (BC11);
\draw (BC12) -- (C1);
\draw (C1) -- (CD11);
\draw (CD12) -- (D1);
\draw (D1) -- (DA11);
\draw (DA12) -- (A1);

\draw (A1) -- (AC11);
\draw (AC12) -- (C1);


\draw (B1) to[out=45,in=45,looseness=2] (D1);
\draw[fill=white, draw=white] (0.3,1.1) rectangle (0.42,1.3);


\node[circle, fill=black, inner sep=2pt] (A2) at (2,0) {};
\node[circle, fill=black, inner sep=2pt] (B2) at (3,0) {};
\node[circle, fill=black, inner sep=2pt] (C2) at (3,1) {};
\node[circle, fill=black, inner sep=2pt] (D2) at (2,1) {};

\coordinate (AB21) at ($(A2)!0.45!(B2)$);
\coordinate (AB22) at ($(A2)!0.55!(B2)$);
\coordinate (BC21) at ($(B2)!0.7!(C2)$);
\coordinate (BC22) at ($(B2)!0.8!(C2)$);
\coordinate (CD21) at ($(C2)!0.45!(D2)$);
\coordinate (CD22) at ($(C2)!0.55!(D2)$);
\coordinate (DA21) at ($(D2)!0.2!(A2)$);
\coordinate (DA22) at ($(D2)!0.3!(A2)$);
\coordinate (AC21) at ($(A2)!0.2!(C2)$);
\coordinate (AC22) at ($(A2)!0.3!(C2)$);

\draw (A2) -- (AB21);
\draw (AB22) -- (B2);
\draw (B2) -- (BC21);
\draw (BC22) -- (C2);
\draw (C2) -- (CD21);
\draw (CD22) -- (D2);
\draw (D2) -- (DA21);
\draw (DA22) -- (A2);

\draw (A2) -- (AC21);
\draw (AC22) -- (C2);


\draw (B2) to[out=45,in=45,looseness=2] (D2);
\draw[fill=white, draw=white] (3.2,0.4) rectangle (3.35,0.53);


\node[circle, fill=black, inner sep=2pt] (A3) at (4,0) {};
\node[circle, fill=black, inner sep=2pt] (B3) at (5,0) {};
\node[circle, fill=black, inner sep=2pt] (C3) at (5,1) {};
\node[circle, fill=black, inner sep=2pt] (D3) at (4,1) {};

\coordinate (AB31) at ($(A3)!0.2!(B3)$);
\coordinate (AB32) at ($(A3)!0.3!(B3)$);
\coordinate (BC31) at ($(B3)!0.2!(C3)$);
\coordinate (BC32) at ($(B3)!0.3!(C3)$);
\coordinate (CD31) at ($(C3)!0.7!(D3)$);
\coordinate (CD32) at ($(C3)!0.8!(D3)$);
\coordinate (DA31) at ($(D3)!0.45!(A3)$);
\coordinate (DA32) at ($(D3)!0.55!(A3)$);
\coordinate (AC31) at ($(A3)!0.7!(C3)$);
\coordinate (AC32) at ($(A3)!0.8!(C3)$);

\draw (A3) -- (AB31);
\draw (AB32) -- (B3);
\draw (B3) -- (BC31);
\draw (BC32) -- (C3);
\draw (C3) -- (CD31);
\draw (CD32) -- (D3);
\draw (D3) -- (DA31);
\draw (DA32) -- (A3);

\draw (A3) -- (AC31);
\draw (AC32) -- (C3);


\draw (B3) to[out=45,in=45,looseness=2] (D3);
\draw[fill=white, draw=white] (5.1,1.1) rectangle (5.3,1.3);
\end{tikzpicture}
\caption{Partitions $\mathcal{P}_1$, $\mathcal{P}_2$, $\mathcal{P}_3$ in the proof of Proposition~\ref{prop:K4}.}
\label{fig:K4}
\end{figure}

Since $\fvsnum(K_4) = 2$, by Proposition~\ref{prop:FVSnum}, we have $\mmsrank(K_4,3) \le 5$.
It remains to show that $\mmsrank(K_4,3) \ge 5$.
By Proposition~\ref{prop:MMS-overlap}, it suffices to construct $4$-partitions $\mathcal{P}_1,\mathcal{P}_2,\mathcal{P}_3$ for which there do not exist disjoint pieces $X_1,X_2,X_3$ such that $X_i\in\mathcal{P}_i$ for each $i\in[3]$.
We illustrate such partitions in \Cref{fig:K4}.
For each partition, each of the four pieces contains exactly one vertex together with parts of the three edges incident to that vertex; however, these parts have different lengths for different partitions.
One can verify that it is impossible to choose one piece from each partition so that the no two of the three chosen pieces overlap.

\subsection*{Proof of \Cref{thm:Km-lower}}

We will consider $m$-partitions of $K_m$ that consist solely of singleton
pieces, i.e., where each piece contains exactly one vertex and each vertex is
contained in exactly one piece in each partition. 
Specifically, for integers $m, n \ge 2$, we will say that $m$-partitions $\mathcal{P}_1, \dots,
\mathcal{P}_n$ of $K_m$ \emph{sufficiently cover}~$K_m$ if

\begin{enumerate}
    \item there do not exist pairwise disjoint pieces $X_1, \dots, X_n$ with $X_i \in \mathcal{P}_i$ for each $i\in[n]$, and
    \item $|\vertices{X}| = 1$ for every $i \in [n]$ and $X \in \mathcal{P}_i$.
\end{enumerate}

Notice that the existence of $n$ partitions that sufficiently cover $K_m$ guarantees that
\[\mmsrank(K_m) \ge \mmsrank(K_m, n) - n > m - n.\]

The core idea for proving \Cref{thm:Km-lower} is to show that given $n$
partitions that sufficiently cover $K_m$, there exist $n + 1$ partitions that
sufficiently cover $K_{m'}$ whenever $m < m' \le 2m$. 
Then, the result follows
directly from an inductive argument.
This idea is captured in the following lemma.

\begin{lemma}\label{lem:sufficient-cover-extension}
    Let $m, n \ge 2$ be integers such that there exist $m$-partitions $\mathcal{P}_1,\dots,\mathcal{P}_n$ that sufficiently cover $K_m$. Then, for every $m' \in \{m+1,\dots,2m\}$, there exist $m'$-partitions $\mathcal{Q}_1,\dots,\mathcal{Q}_{n+1}$ that sufficiently cover $K_{m'}$.
\end{lemma}

\begin{proof}
    We number the vertices of $K_m$ and $K_{m'}$ from $0$ to $m - 1$ and from $0$ to $m' - 1$, respectively. 
    Without loss of generality, we can assume that the pieces $P_{i,j} \in \mathcal{P}_i$ are $0$-indexed so that $\vertices{P_{i,j}} = \{j\}$ for $0 \le j < m$. 
    Further, we assume without loss of generality that each edge has length~$1$ in any graph considered.

    To simplify notation, we will construct $m'$-partitions $\mathcal{P}'_1, \dots, \mathcal{P}'_n$ of a variant of $K_{m'}$ in which each edge $\{a, b\}$ is split into three parts $\{a, s_{a,b}\}$, $\{s_{a, b}, s_{b, a}\}$, and $\{s_{b, a}, b\}$, where $s_{a, b}$ and $s_{b, a}$ are new vertices. 
    Note that in our model, this graph is equivalent to $K_{m'}$.
    
    We now construct $m'$-partitions $\mathcal{P}'_1, \dots, \mathcal{P}'_{n}$ of our variant of the graph $K_{m'}$; we will construct $\mathcal{P}'_{n+1}$ later. 
    For each $i\in [n]$ and $0 \le j < m'$, construct $P'_{i,j} \in \mathcal{P}'_i$ as follows. 
    For each edge $\{j, \ell\}$ emanating from vertex $j$ in $K_{m'}$, let $P'_{i,j}$ consist of the entirety of the edge $\{j, s_{j, \ell}\}$ and, if $j \not\equiv \ell \pmod{m}$, the equivalent parts (if any) of $\{s_{j, \ell}, s_{\ell, j}\}$ as $P_{i,(j \bmod m)} \in \mathcal{P}_i$ contains for the edge $\{j \bmod m,\, \ell \bmod m\}$ in $K_m$. 
    One can verify that $P'_{i,j}$ is connected and contains exactly one vertex from the original graph $K_{m'}$. 
    Furthermore, any two distinct pieces $P'_{i,j}, P'_{i,{j'}} \in \mathcal{P}'_i$ cannot overlap. 
    Indeed, any overlap would have to occur on the edge $\{s_{j, j'}, s_{j', j}\}$. 
    If $j \equiv j' \pmod{m}$, then no interval of the edge is contained in either piece. 
    Else, $j \not\equiv j' \pmod{m}$, and the intervals contained in the pieces mirror those of the edge $\{j \bmod m,\, j' \bmod m\}$ in $K_m$ contained in $P_{i,(j \bmod m)},P_{i,(j' \bmod m)} \in \mathcal{P}_i$.
    Since $P_{i,(j \bmod m)}$ and $P_{i,(j' \bmod m)}$ do not overlap, neither can $P'_{i,j}$ and $P'_{i,j'}$.

    Notice that the construction of $\mathcal{P}'_1, \dots, \mathcal{P}'_n$ mirrors that of $\mathcal{P}_1, \dots, \mathcal{P}_n$. 
    In fact, for any $0 \le j, \ell < m'$ where $j \not\equiv \ell \pmod{m}$ or $j = \ell$, and any $i, i' \in [n]$, the two pieces $P'_{i,j} \in \mathcal{P}'_i$ and $P'_{i',\ell} \in \mathcal{P}'_{i'}$ overlap if and only if the pieces $P_{i,(j \bmod m)} \in \mathcal{P}_i$ and $P_{i',(\ell \bmod m)} \in \mathcal{P}_{i'}$ overlap.
    (In particular, if $j = \ell$, these pairs of pieces always overlap.)
    Thus, for any set $S$ of $m$ vertices from $K_{m'}$ such that no two vertices in $S$ are congruent modulo $m$, there do not exist pairwise disjoint pieces $X'_1, \dots, X'_n$ such that $\vertices{X'_i} \cap S \neq \emptyset$ and $X'_i \in \mathcal{P}'_i$ for all $i \in [n]$. 
    We therefore wish to construct each piece $P \in \mathcal{P}'_{n + 1}$ in such a way that for every $0 \le r < m' - m$, the piece $P$ either overlaps the piece containing vertex $r$ in every other partition $\mathcal{P}'_i$, or overlaps the piece containing vertex $m + r$ in every other partition $\mathcal{P}'_i$.

    For $0\le j < m'$, we construct $P'_{(n+1),j} \in \mathcal{P}'_{n + 1}$ as follows. 
    For every edge $\{j, \ell\}$ emanating from vertex $j$ in $K_{m'}$, let $P'_{(n+1),j}$ consist of:
    \begin{enumerate}[(i)]
        \item\label{item:lem:sufficient-cover-extension:1} if $(\ell - j) \bmod 2m < m$: the entirety of the edge $\{j, s_{j, \ell}\}$ and the edge $\{s_{j, \ell}, s_{\ell, j}\}$, along with the open interval of length $1/2$ adjacent to $s_{\ell, j}$ on the edge $\{s_{\ell, j}, \ell\}$;
        \item if $(\ell - j) \bmod 2m \ge m$: the half-open interval of length $1/2$ adjacent to $j$ on the edge $\{j, s_{j, \ell}\}$, including~$j$.
    \end{enumerate}
    One can verify that $P'_{(n+1),j}$ is connected and contains exactly one vertex from the original graph $K_{m'}$. 
    Moreover, two distinct pieces $P'_{(n+1),j},P'_{(n+1),j'} \in \mathcal{P}'_{n + 1}$
    can only overlap on the edges along the path $j, s_{j, j'}, s_{j', j}, j'$. For
    there to be any overlap, the condition in~(\ref{item:lem:sufficient-cover-extension:1}) must hold for the edge $\{j, j'\}$ in $K_{m'}$ for both pieces.
    As $j \not\equiv j' \bmod 2m$, we have
    \[((j - j') \bmod 2m) + ((j' - j) \bmod 2m) = 2m.\]
    Thus, the condition in~(\ref{item:lem:sufficient-cover-extension:1}) can hold for the edge $\{j, j'\}$ for at most one of the pieces, which means that the pieces cannot overlap.

    Now, we claim that there do not exist pairwise disjoint pieces $X'_1, \dots, X'_{n + 1}$ with $X'_i \in \mathcal{P}'_i$. 
    Let $X'_{n + 1}$ be any piece in~$\mathcal{P}'_{n + 1}$, and let $j$ be the vertex from the original graph $K_{m'}$ contained in $X'_{n + 1}$.
    Then, $X'_{n + 1}$ overlaps every piece in~$\mathcal{P}'_i$ for $i \in [n]$ that contains a vertex whose number appears in the set $T \coloneqq \{j' \bmod 2m : j \le j' < j + m\}$.
    Since the complement $\{0,1,\dots,m'-1\} \setminus T$ does not contain two integers that are congruent modulo $m$, the non-existence of $X'_1, \dots, X'_{n + 1}$ follows from the previously mentioned observation on the structure of $\mathcal{P}'_1, \dots, \mathcal{P}'_n$.

    Finally, we convert the partitions $\mathcal{P}'_i$ into partitions $\mathcal{Q}_i$ for $K_{m'}$ by considering each path $a, s_{a,b}, s_{b, a}, b$ as the single edge $\{a, b\}$.
    This yields $m'$-partitions $\mathcal{Q}_1, \dots, \mathcal{Q}_{n+1}$ that sufficiently cover $K_{m'}$, as desired.
\end{proof}

With Lemma~\ref{lem:sufficient-cover-extension} in hand, we now prove \Cref{thm:Km-lower} via an inductive argument.

\begin{proof}[Proof of \Cref{thm:Km-lower}]
    For $m = 3$, the result follows directly from \Cref{thm:lower-maxcycle}. 
    For $m \ge 4$, we wish to show that there exist $n_m$ $m$-partitions that sufficiently cover $K_{m}$, where $n_m \coloneqq \lceil \log_2(m / 4) \rceil + 3$. 
    Once we have this, it follows that
    \begin{align*}
        \mmsrank(K_m) &\ge \mmsrank(K_m, n_m) - n_m \\
                      &> m - n_m \\
                      &= m - \lceil \log_2(m / 4)\rceil - 3 \\
                      &= m - \lceil \log_2 m \rceil - 1,
    \end{align*}
    which implies that $\mmsrank(K_m) \ge m - \lceil \log_2 m \rceil$.

    The proof of Proposition~\ref{prop:K4} constructs three $4$-partitions that sufficiently
    cover $K_4$. 
    Since
    \[n_4 = \lceil \log_2(4/4) \rceil + 3 = 3,\]
    the property holds for $m = 4$. 
    For $m > 4$, assume inductively that the property holds whenever $4 \le m' < m$, and let $m'' = 2^{\lfloor \log_2 (m - 1)\rfloor}$. 
    Observe that $4 \le m'' < m \le 2m''$ and $n_{m} = n_{m''} + 1$. 
    Thus, the
    existence of $n_m$ $m$-partitions that sufficiently cover $K_{m}$ follows
    directly from Lemma~\ref{lem:sufficient-cover-extension}.
\end{proof}

Note that the proof of \Cref{thm:Km-lower} makes use of three $4$-partitions that sufficiently cover $K_4$ as a base case. 
Any improvement to the base case, e.g., four $9$-partitions that sufficiently cover $K_9$, would immediately strengthen the result through the same method.

\subsection*{Proof of \Cref{thm:treewidth-upper}}

We prove the statement by induction on~$n$.
For the base case $n = 1$, there always exists an MMS allocation, and $\mmsrank(G,1) = 1 = (1-1)\tw(G) + 1$. 
For the inductive step, assume that the statement holds for $n-1$ where $n\ge 2$ (and for every graph~$G$); we will show that it also holds for~$n$.
Let $\mathbf{P} = (\mathcal{P}_1,\dots,\mathcal{P}_n)$ be a collection of $1$-out-of-$((n-1)\tw(G) + n)$ MMS partitions, one for each agent $i\in N$.

First, assume that there exists an edge piece in some agent's partition.
By Lemma~\ref{lem:edge-overlap}, there is an edge piece~$X$ from the partition of some agent $i\in N$ such that for any $j\in N$, the piece~$X$ overlaps at most two pieces from $\mathcal{P}_j$.
If we give $X$ to agent~$i$ and remove pieces from all other agents' partitions that overlap with~$X$, every remaining agent still has at least $(n-1)\tw(G) + (n-2)$ pieces left.
Note that the remaining graph $G'$ satisfies $\tw(G') \le \tw(G)$.
Indeed, we can use the same tree decomposition for~$G'$ as for~$G$, with the modification that (1) any vertex removed due to the removal of~$X$ is removed; and (2) for any additional vertex $x$ of $G'$ created due to the removal of~$X$, if $x$ is adjacent to an original vertex $y$ of~$G$, then we create a new node~$t$ with $V_t = \{x,y\}$, and add an edge between $t$ and an arbitrary original node containing~$y$.
Hence, by our inductive hypothesis, we have
\begin{align*}
\mmsrank(G',n-1) 
&\le (n-2)\tw(G') + (n-1) \\
&\le (n-2)\tw(G) + (n-1) \\
&\le (n-1)\tw(G) + (n-2).
\end{align*}
This means that each of the remaining $n-1$ agents can choose one piece from her $(n-1)\tw(G) + (n-2)$ pieces in such a way that the $n-1$ chosen pieces do not overlap.
Therefore, a $1$-out-of-$((n-1)\tw(G) + n)$ MMS allocation exists in this case.

Assume now that no agent's partition contains any edge piece.
By Lemma~\ref{lem:treewidth-remove}, there exists a piece $X$ in some agent~$i$'s partition such that $X$ overlaps at most $\tw(G) + 1$ pieces of any other agent's partition.
If we give $X$ to agent~$i$ and remove pieces from all other agents' partitions that overlap with $X$, every remaining agent still has at least 
\begin{align*}
&((n-1)\tw(G) + n) - (\tw(G) + 1) \\
&= (n-2)\tw(G) + (n-1)
\end{align*}
pieces left.
By the same reasoning as in the previous case, the graph~$G'$ after removing~$X$ satisfies $\tw(G') \le \tw(G)$.
Hence, by our inductive hypothesis, we have
\begin{align*}
\mmsrank(G',n-1) 
&\le (n-2)\tw(G') + (n-1) \\
&\le (n-2)\tw(G) + (n-1).
\end{align*}
This means that each of the remaining $n-1$ agents can choose one piece from her $(n-2)\tw(G) + (n-1)$ pieces in such a way that the $n-1$ chosen pieces do not overlap.
Therefore, a $1$-out-of-$((n-1)\tw(G) + n)$ MMS allocation exists in this case as well.
It follows that $\mmsrank(G,n) \le (n-1)\tw(G) + n$, completing the induction.

\subsection*{Proof of Lemma~\ref{lem:treewidth-remove}}

We say that a tree decomposition $(T,\mathcal{V})$ is \emph{non-redundant} if there do not exist $t_1,t_2\in T$ such that $t_1$ and $t_2$ are adjacent and $V_{t_1}\subseteq V_{t_2}$.
Every graph~$G$ admits a non-redundant tree decomposition whose width equals the treewidth of~$G$ \citep[p.~69]{AlthausZi20}.
For a subset of vertices $S\subseteq V$, let $T(S)$ denote the subgraph of~$T$ induced by the nodes $t\in T$ such that $V_t\cap S \ne \emptyset$.

We first prove the following lemma, which shows that for any connected set of vertices of~$G$, the bags of $T$ containing these vertices are also connected.

\begin{lemma}
\label{lem:tree-connected}
Let $G = (V,E)$ be a graph, $S\subseteq V$ be a connected set of vertices, and $(T,\mathcal{V})$ be a tree decomposition of~$G$.
Then, $T(S)$ is connected.
\end{lemma}

\begin{proof}
Let $t_1,t_2\in T(S)$.
It suffices to show that $t_1$ and~$t_2$ are connected in $T(S)$.
By definition of~$T(S)$, there exist $x,y\in S$ such that $x\in V_{t_1}$ and $y\in V_{t_2}$.
If $x = y$, then by property~(iii) of a tree decomposition, the bag of every node on the path between $t_1$ and $t_2$ also contains~$x$, so every node on this path also belongs to~$T(S)$.

Assume now that $x\neq y$.
Since $S$ is connected in~$G$, there exists a path $(x,z_1,\dots,z_\ell, y)$ in the graph~$G$ restricted to~$S$ (possibly $\ell = 0$).
Consider any pair of adjacent vertices on this path, say, $\{x,z_1\}$.
By property~(ii) of a tree decomposition, there exists a node $t\in T$ such that $x,z_1\in V_t$.
By property~(iii), $T(\{x\})$ forms a connected subtree of~$T$, and so does $T(\{z_1\})$.
Therefore, $T(\{x,z_1\})$ also forms a connected subtree of~$T$.
The same holds true for every pair of adjacent vertices on the path $(x,z_1,\dots,z_\ell, y)$.
It follows that  $T(\{x,z_1,\dots,z_\ell,y\})$ forms a connected subtree of~$T$, so $t_1$ and $t_2$ are connected in~$T(S)$.
\end{proof}

We now proceed to the proof of Lemma~\ref{lem:treewidth-remove}.
If $k \le \tw(G) + 1$, then we can take an arbitrary piece~$P$.
Assume therefore that $k > \tw(G) + 1$.
Let $(T,\mathcal{V})$ be a non-redundant tree decomposition of~$G$ of minimum width.
Root $T$ at an arbitrary node~$t$.
We claim that there exists a node $t_1\ne t$ of~$T$ satisfying the following two properties.
\begin{enumerate}[(a)]
\item For some piece $X$ in some partition of $\mathbf{P}$, it holds that $T(\vertices{X})$ is contained in the subtree rooted at $t_1$.
\item For every node $t'\ne t_1$ in the subtree rooted at~$t_1$, property~(a) does not hold when $t_1$ is replaced by~$t'$.
\end{enumerate}
To see why this claim holds, consider the partition~$\mathcal{P}_1$.
Since $\mathcal{P}_1$ does not contain any edge piece by assumption, for every piece $X'\in\mathcal{P}_1$, it holds that $\vertices{X'}$ is nonempty and induces a connected subgraph of~$G$.
By Lemma~\ref{lem:tree-connected}, $T(\vertices{X'})$ is connected.
Since there are at least $\tw(G)+2$ pieces in~$\mathcal{P}_1$ but at most $\tw(G)+1$ vertices in $V_t$, there exists a piece  $X'\in\mathcal{P}_1$ such that $T(\vertices{X'})$ does not contain~$t$.
Hence, $T(\vertices{X'})$ must be contained in the subtree rooted at some node different from~$t$.
Let $t_1$ be the furthest node from~$t$ such that for some piece~$X$ in some partition of $\mathbf{P}$, it holds that $T(\vertices{X})$ is contained in the subtree rooted at~$t_1$.
Therefore, $t_1$ satisfies both (a) and (b).
Let $X$ be the corresponding piece.

Let $t_0$ be the parent node of~$t_1$ (possibly $t_0 = t$), and let $S = V_{t_0}\cap V_{t_1}$.
Since $(T,\mathcal{V})$ is non-redundant, $V_{t_0}\setminus S \ne \emptyset$ and $V_{t_1}\setminus S \ne \emptyset$.
Observe that for any vertex $x\not\in S$ contained in the bag associated with a node in the subtree rooted at~$t_1$ and any vertex $y\not\in S$ contained in the bag associated with a node in the remainder of $T$, there is no edge between $x$ and~$y$ in $G$.
Indeed, if there is such an edge, then by property~(ii) of a tree decomposition, $x$ and $y$ must both belong to $V_{t'}$ for some node $t'$.
Also, by property~(iii), the nodes whose bags contain~$x$ form a connected subtree of~$T$, and the same holds for~$y$.
Hence, either $x\in S$ or $y\in S$, a contradiction.
This means that removing~$S$ along with every edge connecting two vertices from~$S$ (but not edges incident to only one vertex from~$S$) breaks~$G$ into at least two connected components.

Since $T(\vertices{X})$ is contained in the subtree rooted at~$t_1$, we have $\vertices{X} \cap S = \emptyset$.
Moreover, since $X$ is not an edge piece, it cannot contain a part of any edge connecting two vertices from~$S$.
Hence, after removing $S$ along with every edge connecting two vertices from~$S$, the piece~$X$ is contained in one of the connected components.

Assume for contradiction that $X$ overlaps more than $\tw(G)+1$ pieces of $\mathcal{P}_j$ for some $j\in[r]$.
As $|V_{t_1}|\le \tw(G)+1$ and each vertex can be contained in at most one piece of~$\mathcal{P}_j$, there exists a piece $Y\in\mathcal{P}_j$ such that $Y$ overlaps with $X$ and $\vertices{Y}\cap V_{t_1} = \emptyset$.
Since $Y$ overlaps with $X$ and is not an edge piece, $Y$ must contain either a vertex in~$S$ or a vertex in the same connected component as $X$ after removing $S$.
If $Y$ contains a vertex in~$S$, then $\vertices{Y}\cap V_{t_1} \ne \emptyset$, a contradiction.
Hence, $Y$ contains a vertex in the same connected component as $X$ after removing~$S$.

We claim that for every vertex~$y$ in this connected component, $T(\{y\})$ is contained in the subtree rooted at~$t_1$.
Indeed, this is true if $y\in\vertices{X}$.
Else, $y$ can be reached from a vertex $x\in \vertices{X}$ via a path within this connected component, say, $x,z_1,\dots,z_\ell,y$ (possibly $\ell = 0$).
Recall that all of these vertices do not belong to~$S$.
Consider any pair of adjacent vertices on this path, say, $\{x,z_1\}$.
By property~(ii) of a tree decomposition, there exists a node $t\in T$ such that $x,z_1\in V_t$.
Since $T(\vertices{X})$ is contained in the subtree rooted at~$t_1$, the node~$t$ must belong to this subtree.
By property~(iii), $T(\{z_1\})$ forms a connected subtree of~$T$.
Moreover, since $z_1\not\in S$, the subtree $T(\{z_1\})$ must be contained in the subtree rooted at $t_1$.
Applying a similar argument repeatedly, we find that $T(\{z_2\}),\dots,T(\{z_\ell\}),T(\{y\})$ are all contained in the subtree rooted at~$t_1$, as claimed.
This means that $T(\vertices{Y})$ shares at least one node with the subtree rooted at~$t_1$.
Recall also that $T(\vertices{Y})$ is connected by Lemma~\ref{lem:tree-connected}.
Now, $\vertices{Y}\cap V_{t_1} = \emptyset$ implies that $T(\vertices{Y})$ is contained in the subtree rooted at a child of~$t_1$.
Therefore, $t_1$ does not satisfy property~(b).
This yields the desired contradiction.

\subsection*{Proof of Proposition~\ref{prop:treewidth-lower}}

Recall that for any~$r\ge 1$, the treewidth of a complete graph~$K_r$ is $r-1$.
If $n = 1$, the statement holds for $G = K_{s+1}$, as $\mmsrank(G,1) = 1 = 0\cdot\tw(G) + 1$.

Assume from now on that $n\ge 2$.
Construct a graph $K'_{s+1}$ by starting with $K_{s+1}$ and adding, for each pair of distinct vertices $x,y$, a new vertex $z_{x,y}$ along with edges $\{x,z_{x,y}\}$ and $\{y,z_{x,y}\}$.
Observe that $\tw(K'_{s+1}) = \tw(K_{s+1}) = s$.
Indeed, $\tw(K'_{s+1}) \ge \tw(K_{s+1})$ because given a tree decomposition of $K'_{s+1}$, we can turn it into a tree decomposition of $K_{s+1}$ of at most the same width by removing the extra vertices.
Also, $\tw(K'_{s+1}) \le s$ due to the tree decomposition where the tree is a star with $s(s+1)/2$ leaf nodes, the center node contains all $s+1$ original vertices, and each leaf node contains a distinct pair of original vertices $x,y$ together with the corresponding new vertex $z_{x,y}$.

As an intermediate step, we will construct a collection of $(s+1)$-partitions $(\mathcal{P}_1,\dots,\mathcal{P}_n)$ of $K'_{s+1}$ such that for every pair of distinct partitions $\mathcal{P}_i, \mathcal{P}_j$ and every $X\in\mathcal{P}_i$ and $Y\in\mathcal{P}_j$, the pieces $X$ and $Y$ overlap.
Each partition is constructed in the following way.
Each piece is given a distinct original vertex~$x$ along with a nonempty interval of the edge $\{x,y\}$ for every original vertex $y\ne x$, such that the piece containing~$y$ receives the nonempty part of $\{x,y\}$ not given to the piece containing~$x$.
The part of $\{x,y\}$ given to the piece containing~$x$ in one partition is of a different length than the corresponding part in any other partition.
Furthermore, each piece containing~$x$ also receives a nonempty part of the path $(x,z_{x,y},y)$, such that if the piece containing~$x$ in one partition receives a shorter part of the edge $\{x,y\}$ than the piece containing~$x$ in another partition, then the former piece receives a longer part of the path $(x,z_{x,y},y)$ than the latter piece.
Moreover, for each partition, the entire path $(x,z_{x,y},y)$ is covered by the pieces in the partition.

Let $X\in\mathcal{P}_i$ and $Y\in\mathcal{P}_j$ be pieces in any two distinct partitions.
We claim that $X$ and $Y$ overlap.
Indeed, if there is an original vertex~$x$ (of $K_{s+1}$) such that $x\in\vertices{X}$ and $x\in\vertices{Y}$, then both $X$ and $Y$ contain a nonempty interval in every edge incident to~$x$, and must therefore overlap.
Otherwise, there exist distinct original vertices $x,y$ such that $x\in\vertices{X}$ and $y\in\vertices{Y}$.
If $X$ and $Y$ overlap on the edge $\{x,y\}$, the claim holds.
Else, by our construction, $X$ and $Y$ must overlap on the path $(x,z_{x,y},y)$ instead, and the claim again holds.

Finally, let the graph $G_{s,n}$ be obtained by taking $n-1$ disjoint copies of $K'_{s+1}$.
Observe that $\tw(G_{s,n}) = \tw(K'_{s+1}) = s$.
Indeed, $\tw(G_{s,n}) \ge \tw(K'_{s+1})$ because given a tree decomposition of $G_{s,n}$, we can turn it into a tree decomposition of $K'_{s+1}$ of at most the same width by removing the vertices from all but one of the $n-1$ copies.
Also, $\tw(G_{s,n}) \le \tw(K'_{s+1})$ because given a tree decomposition of $K'_{s+1}$, we can create $n-1$ corresponding copies and connect them into a tree arbitrarily.
Now, construct a collection of $(n-1)(s+1)$-partitions of $G_{s,n}$ by taking the union of the previously constructed $(s+1)$-partitions across the $n-1$ copies; note that there are still $n$ partitions in this collection.
Suppose for contradiction that we can take one piece from each partition so that the $n$ chosen pieces do not overlap.
By the pigeonhole principle, two of these pieces must belong to the same copy of $K'_{s+1}$.
By our previous argument, these two pieces must overlap, a contradiction.
Therefore, by Proposition~\ref{prop:MMS-overlap}, we have
\begin{align*}
\mmsrank(G_{s,n}, n)
&\ge (n-1)(s+1) + 1 \\
&= (n-1)s + n \\
&= (n-1)\tw(G_{s,n}) + n.
\end{align*}
By \Cref{thm:treewidth-upper}, it follows that $\mmsrank(G_{s,n}, n) = (n-1)\tw(G_{s,n}) + n$, as desired.

While the graph $G = G_{s,n}$ in this proof is disconnected when $n\ge 3$, we can obtain a connected graph~$G$ satisfying the requirements of the proposition by simply adding edges to connect the different copies of $K'_{s+1}$ in $G_{s,n}$.
In particular, we add one edge to connect the first and second copies, one edge to connect the second and third copies, and so on.
Note that this does not increase the treewidth, since for each pair of consecutive copies, we can connect the corresponding tree decompositions via a node that contains the two connected vertices.

\end{document}